%% file: main.tex
\documentclass[conference]{IEEEtran}
\IEEEoverridecommandlockouts
\usepackage{multirow}
\usepackage{mathrsfs}
\usepackage{subfigure}
\usepackage{enumitem}
\usepackage{balance}
\usepackage{marvosym}
\usepackage{booktabs}
\usepackage{graphicx}
\usepackage{array}
\newcolumntype{C}[1]{>{\centering\arraybackslash}p{#1}}
\usepackage[hidelinks]{hyperref}

\usepackage{cite}
\usepackage{amsmath,amssymb,amsfonts,amsthm}
\newtheoremstyle{mydefstyle}
  {3pt}        
  {3pt}        
  {\normalfont} 
  {}           
  {\itshape}   
  {.}          
  {0.5em}      
  {}           

\usepackage{algorithmic}

\theoremstyle{mydefstyle}
\newtheorem{myDef}{Definition}
\theoremstyle{plain}
\newtheorem{lemma}{Lemma}
\usepackage{algorithm}
\usepackage{algorithmic}
\usepackage{graphicx}
\usepackage{textcomp}
\usepackage{xcolor}
\usepackage{float}
\def\BibTeX{{\rm B\kern-.05em{\sc i\kern-.025em b}\kern-.08em
    T\kern-.1667em\lower.7ex\hbox{E}\kern-.125emX}}

\begin{document}

\title{
TrajDC: Efficient Trajectory Similarity Learning with Length-Adaptive Dataset Condensation
}

\author{
\IEEEauthorblockN{
Yupu Zhang\textsuperscript{1},
Liwei Deng\textsuperscript{2\textdagger},
Hao Miao\textsuperscript{3},
Ximu Zeng\textsuperscript{1},
Yan Zhao\textsuperscript{3},
Kai Zheng\textsuperscript{1,\textdagger}
}
\IEEEauthorblockA{
\textsuperscript{1}University of Electronic Science and Technology of China, Chengdu, China}
\IEEEauthorblockA{
\textsuperscript{2}Aalborg University, Aalborg, Denmark}
\IEEEauthorblockA{
\textsuperscript{3}Shenzhen Institute for Advanced Study, University of Electronic Science and Technology of China, Shenzhen, China}
\IEEEauthorblockA{
\{zhangyupu, ximuzeng\}@std.uestc.edu.cn,
lide@cs.aau.dk,
\{miaohao, zhaoyan, zhengkai\}@uestc.edu.cn
}
}

\maketitle



\maketitle

\begingroup
\renewcommand{\thefootnote}{}
\footnotetext{

\textsuperscript{\textdagger}Corresponding authors: Liwei Deng and Kai Zheng.}
\endgroup

\begin{abstract}
Trajectory similarity computation is a fundamental task in trajectory analytics.
Learning-based similarity models are effective in practice, yet training them on large trajectory datasets can be costly, especially when models must be retrained under different settings (e.g., architectures or distance measures).
Dataset condensation offers a promising way to replace the original training set with a compact synthetic one, but existing condensation methods are not well suited for trajectory data due to its variable lengths and the need for domain-specific, non-differentiable augmentations.
In this paper, we study trajectory dataset condensation for similarity learning and propose \textbf{TrajDC}.
TrajDC synthesizes a small set of trajectories optimized to support similarity learning.
It treats trajectory length as an optimizable property so that synthetic trajectories can adapt their lengths in a task-driven manner, and it incorporates non-differentiable trajectory augmentations through a contrastive objective that does not require gradients to backpropagate through augmentation operations.
To further stabilize optimization under variable-length synthetic trajectories and provide explicit control over the length characteristics of the condensed trajectory dataset, TrajDC introduces a length-constrained parameter matching objective that explicitly couples length control with parameter matching during condensation.
Extensive experiments on real-world datasets show that models trained on the condensed datasets substantially outperform existing condensation baselines and narrow the gap to full-data training while using significantly fewer training trajectories.
\end{abstract}

\begin{IEEEkeywords}
dataset condendation, trajectory similarity learning, variable length.
\end{IEEEkeywords}

\input{part1_introduction}
\input{part2_problem}

\input{part3_algorithm}
\input{part4_experiment}
\input{part5_related}
\input{part6_conclusion}

\section*{Acknowledgment}
This work is partially supported by NSFC (No. 62472068),  DFF Inge Lehmann grant (No. 4303-00014), and SCRI, The Hong Kong Polytechnic University (No. Q-CDDG).

\section*{AI-Generated Content Acknowledgment}
We use generative AI tools to edit and enhance the clarity, grammar,and style of existing text, in a manner comparable to conventional writing assistants such as Grammarly. Generative AI tools are not involved in any aspect of the intellectual contributions of the paper.

\balance
\bibliographystyle{IEEEtran}
\bibliography{sample}
\end{document}

%% file: part1_introduction.tex
\section{Introduction}

Trajectory similarity computation is a fundamental task in trajectory databases and supports a wide range of spatio-temporal data management applications, 
such as traffic analysis~\cite{lin2023origin}, mobility mining~\cite{wang2024multi}, and location-based services\cite{zhou2024red}.
Recent learning-based approaches~\cite{deng2022efficient,deng2024learning,hu2023spatio,yao2019computing,yao2022trajgat,miao2025federated,han2021graph,fang2022spatio,chang2024revisiting,yang2022tmn,chang2025general,chang2024trajectory, hu2025simrn, si2025having} have demonstrated strong empirical performance by learning similarity functions directly from data.
In practical deployments, however, trajectory similarity models are often trained and retrained under different settings, such as model architectures, similarity measures, or system configurations.
Moreover, with the increasing interest in deploying trajectory analytics on edge or resource-constrained devices, repeatedly training models on full trajectory datasets becomes increasingly impractical.
These factors together motivate the need for more efficient training paradigms for learning-based trajectory similarity models.

Reducing the training cost while preserving similarity learning performance is therefore of critical importance. An effective way to improve training efficiency is coreset construction~\cite{welling2009herding,farahani2009facility,agarwal2004approximating,chai2023goodcore, yuan2026goodtp}. 
Traditional approaches
attempt to select representative subsets of trajectories from the original dataset by heuristic subset selection strategies such as feature matching~\cite{welling2009herding}, geometric coverage~\cite{farahani2009facility,agarwal2004approximating}, and representative sample selection~\cite{chai2023goodcore}. 
More recently, a trajectory-oriented coreset method GoodTP~\cite{yuan2026goodtp} is proposed, which incorporates supervised signals into the selection process and uses hierarchical search to identify more informative trajectories for similarity learning. 
Although these coreset construction methods can effectively reduce the volume of data, they still rely on selecting real samples from the original dataset and do not directly optimize the reduced data for downstream trajectory similarity objectives, 
often leading to inferior retrieval performance of models trained on the resulting coresets~\cite{zhao2021dataset}. 
To address these limitations, dataset condensation~\cite{zhao2023improved} has recently emerged as a promising alternative by synthesizing a compact set of learnable data that enables models trained on the condensed dataset to achieve performance comparable to those trained on the full dataset. While effective in domains such as images~\cite{cazenavette2022dataset,du2023minimizing,zhang2023accelerating} and time series~\cite{miao2024less,liu2024dataset}, extending dataset condensation to trajectory similarity learning remains largely unexplored.

\begin{figure}[t]
    \centering
    \includegraphics[width=\linewidth]{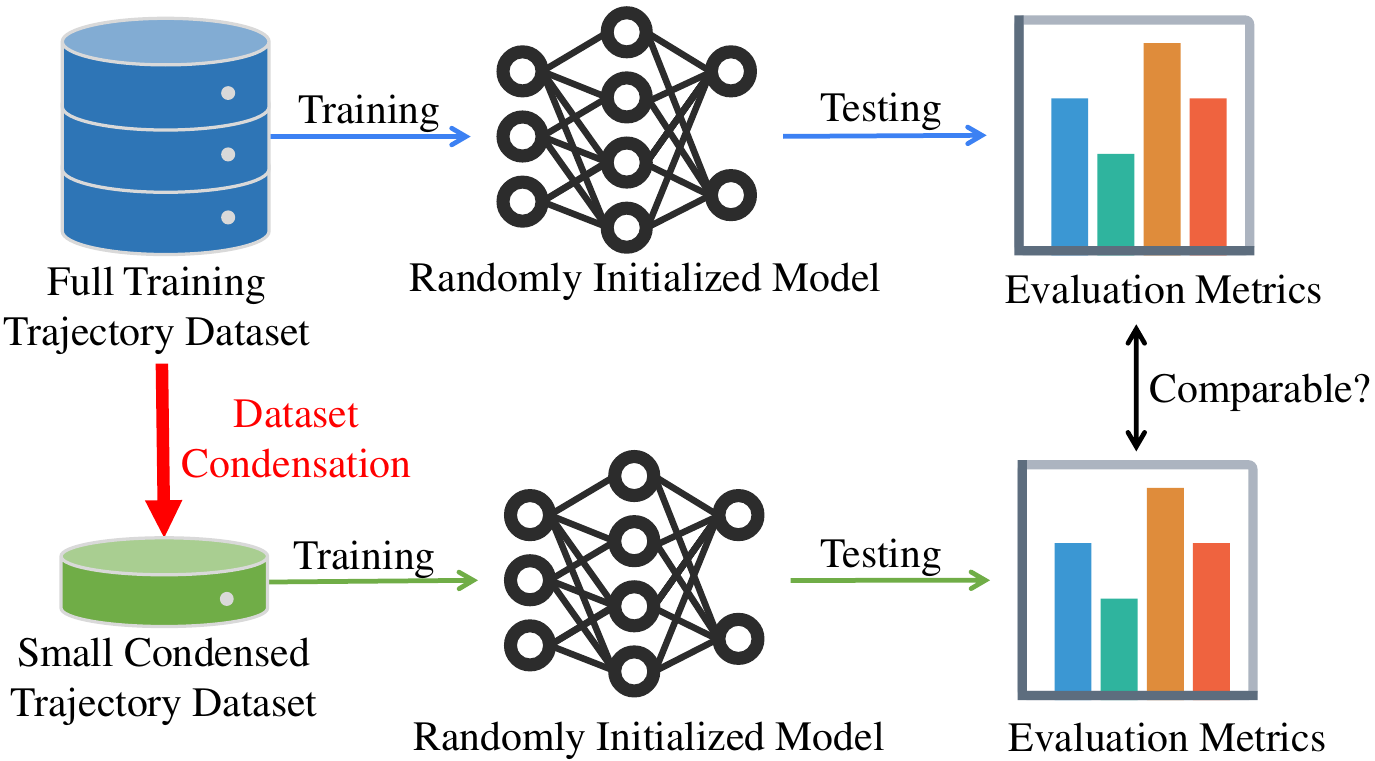}
    \vspace{-0.5cm}
    \caption{Illustration of trajectory dataset condensation}
    \label{fig:dataset_condensation}
    \vspace{-0.2cm}
\end{figure}

In this work, we study the novel problem of \emph{Trajectory Dataset Condensation for Similarity Learning}. As shown in Figure~\ref{fig:dataset_condensation}, given a large trajectory dataset, the goal of this problem is to synthesize a small set of trajectories such that a model trained on the condensed trajectory dataset achieves retrieval performance comparable to that of a model trained on the full training dataset, when both models start from the same random initialization.
Importantly, the condensed trajectories are not required to follow the same statistical properties as the original data. Instead, they are directly optimized to best support the downstream similarity learning objective.

This problem presents two key challenges that existing dataset condensation methods cannot adequately address.  
\textbf{First, trajectory length is a critical yet unconstrained factor in condensation.} Trajectories are variable-length sequences, and trajectory length has a significant impact on similarity computation and embedding learning~\cite{yi1998efficient,VlachosGK02,chen2005robust,alt1995computing}. Unlike previous approaches that implicitly assume fixed-size inputs~\cite{miao2024less,zhao2021datasetaug}
effective trajectory condensation requires treating length as a variable property. Synthetic trajectories should be allowed to adapt their lengths freely during optimization, driven solely by the downstream similarity objective rather than by the original length distribution.  
\textbf{Second, effective trajectory augmentation is inherently non-differentiable.} Data augmentation is widely recognized as an essential component for improving dataset condensation quality. Existing condensation frameworks (e.g., MTT~\cite{zhao2021datasetaug}, DSA~\cite{zhao2021datasetaug}, CondTSC~\cite{liu2024dataset}, etc.
) typically assume that augmentation operations are differentiable, since gradients must be propagated from the task loss back to the synthetic data through augmented samples. In contrast, many natural and effective trajectory augmentations~\cite{chang2023contrastive,deng2022efficient}, such as masking,
resampling, or simplification, are non-differentiable, violating this assumption and preventing their direct use in existing methods.

To address these challenges, we propose the first dataset condensation framework tailored to trajectory similarity learning, namely Efficient \textbf{Traj}ectory Similarity Learning with Length-Adaptive \textbf{D}ataset \textbf{C}ondensation (TrajDC). TrajDC enables \emph{data-driven length variation} by explicitly parameterizing trajectory length and updating it during condensation, so that each synthetic trajectory can adapt its length to the optimization objective.
In addition, TrajDC introduces \emph{length-constraint parameter matching}, which couples length control with the condensation objective and stabilizes optimization under variable-length synthetic data. To incorporate arbitrary non-differentiable trajectory augmentations, TrajDC uses augmented trajectories only as alternative views to construct a similarity-driven objective, without requiring gradients to backpropagate through the augmentation operations. Furthermore, TrajDC is model-agnostic by design, enabling the condensed dataset to generalize across different trajectory similarity models.
Extensive experiments on multiple real-world trajectory datasets show that TrajDC consistently outperforms existing baselines under the same condensation setting, while achieving retrieval performance close to that of training on the full dataset with substantially less training data.

In summary, we make the following contributions:
\begin{itemize}[leftmargin=*]
\item To the best of our knowledge, we are the first to formulate trajectory dataset condensation for similarity learning, aiming to synthesize a compact trajectory dataset that supports efficient training of trajectory similarity models with performance comparable to full-data training.
\item We propose TrajDC, a novel trajectory dataset condensation framework that explicitly treats trajectory length as an optimizable variable, allows the use of arbitrary non-differentiable trajectory augmentations by leveraging augmentation-induced similarity signals, and provides explicit control over the length characteristics through a length-constrained parameter matching objective.
\item We conduct extensive experiments on multiple real-world trajectory datasets under different similarity measures and model architectures, demonstrating that TrajDC substantially reduces training cost while maintaining strong retrieval performance and cross-architecture generalization.
\end{itemize}

The remainder of this paper is organized as follows. Sec.~\ref{sec: problem} introduces the preliminary concepts and formulates the problem of trajectory dataset condensation for similarity learning. Sec.~\ref{sec: algorithm} details the proposed TrajDC framework. Sec.~\ref{sec:exp} presents the experimental results and analysis. Sec.~\ref{sec: related} reviews related work, and Sec.~\ref{sec: conlusion} concludes the paper.

%% file: part2_problem.tex
\section{Preliminary}\label{sec: problem}
\begin{figure*}[htbp]
\centerline{\includegraphics[scale = 0.60]{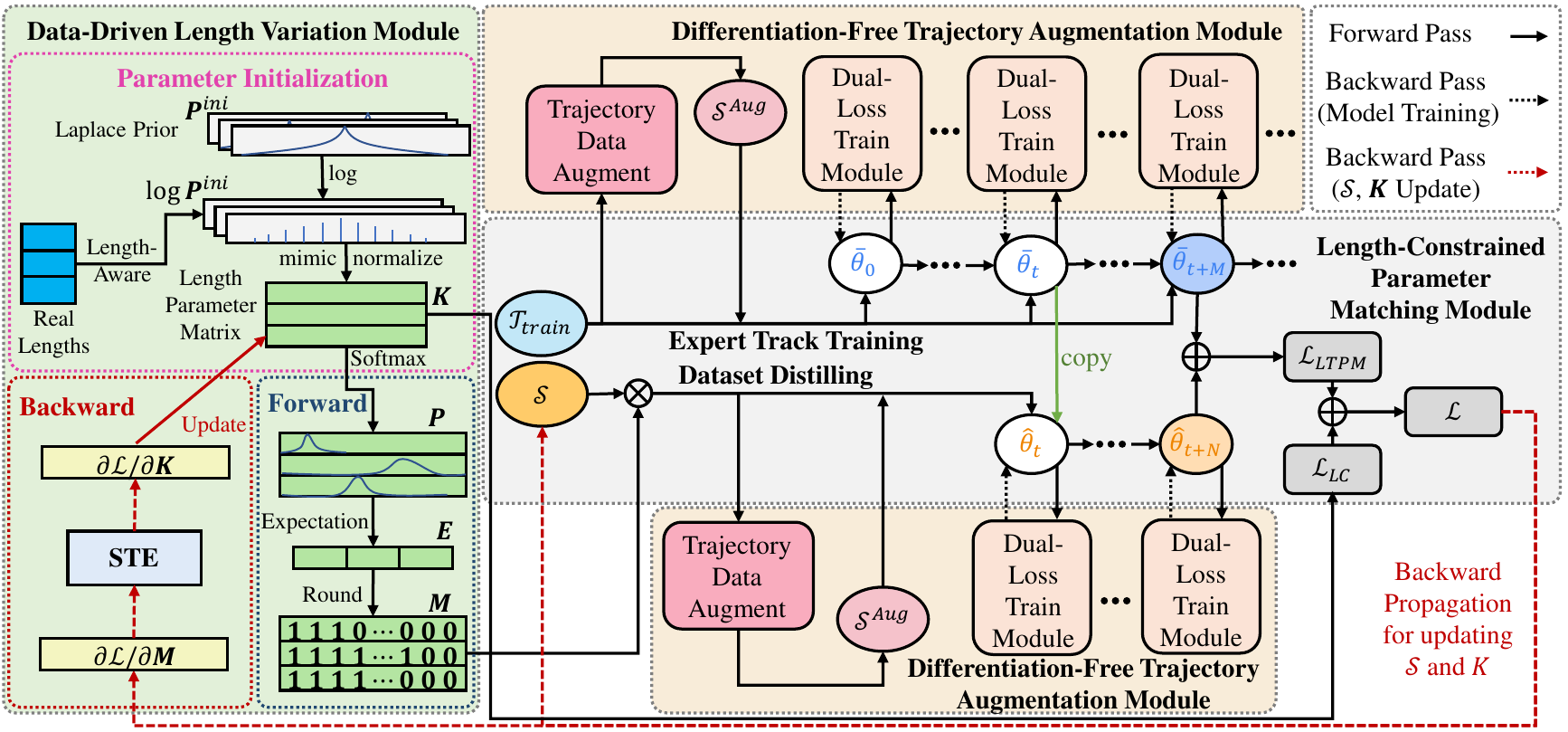}}
\vspace{-0.3cm}
\caption{The overview of TrajDC framework}\label{fig: overview}
\vspace{-0.3cm}
\end{figure*}

In this section, we present the necessary definitions and then define the problem to be addressed. 
\begin{myDef}[Trajectory]
A trajectory $tr$ is a sequence of timestamped geographical points, i.e., $tr=[po_1, \cdots, po_{|tr|}]$, where $po_i=(loc_i, timestamp_i)$ and $|tr| \in [1, m]$ is its length, i.e., the number of timestamped geographical points. Following previous studies~\cite{deng2022efficient,chang2024revisiting,yang2024simformer}, we only focus on the spatial locations of trajectories without considering their timestamps, i.e., $po_i=loc_i=(lon_i, lat_i)$, which is a GPS point.
\end{myDef}

\begin{myDef}[Trajectory Similarity in Free Space]
In free space, given two trajectories $tr_i$ and $tr_j$, we can compute the distance between them using a trajectory distance measure $f_{dis}(\cdot,\cdot)$. This distance can be mapped to a similarity score via a negative exponential normalization function [2], denoted as:
\begin{equation}
y_{ij} = f_{sim}(tr_i, tr_j)=\exp{(-\alpha \cdot f_{dis}(tr_i, tr_j))}
\end{equation}\label{eq: ground-truth}
where $\alpha$ is a tunable parameter controlling the distribution of the mapped similarity values. 
In this paper, we employ three distance measures, i.e., DTW, Hausdorff, and Fr\'echet distance as $f_{\text{dis}}(\cdot, \cdot)$ and set $\alpha$ to 16~\cite{yao2019computing}.
\end{myDef}
Then we denote the dataset for the trajectory similarity learning task as $\mathcal{D} = (\mathcal{T}, \mathbf{Y}^{\mathcal{T}})=(\{tr_i\}_{i=1}^{|\mathcal{T}|}, [y_{ij}]_{|\mathcal{T}| \times |\mathcal{T}|})$, where $\mathcal{T}$ is the trajectory set and $\mathbf{Y}^{\mathcal{T}}$ is the similarity matrix. 

\begin{myDef}[Trajectory Similarity Learning]
The objective of trajectory similarity learning is to learn a function $f_{\theta}: tr \rightarrow \mathbb{R}^d$ that maps a trajectory to a $d$-dimensional vector, such that the similarity between any two trajectories closely matches the similarity between their corresponding vectors. Formally, we aim to minimize:
    \begin{equation}\label{eq: mse_loss}
        \begin{split}
            &\min_{\theta}\sum_{(tr_i, tr_j, y_{ij}) \in \mathcal{D}}{\mathscr{l}(tr_i, tr_j, y_{ij};f_{\theta})} \\
            &=\min_{\theta}\sum_{(tr_i, tr_j, y_{ij}) \in \mathcal{D}}{\left|f_{sim}(tr_i, tr_j)-g_{sim}(f_{\theta}(tr_i), f_{\theta}(tr_j))\right|}
        \end{split}
    \end{equation}
    where $g_{sim}(\cdot, \cdot)$ denotes the similarity between two vectors, which is the Euclidean distance in this paper. 
\end{myDef}

Based on the above definitions, we formally define the \textbf{Trajectory Dataset Condensation for Similarity Learning (TDC-SL)} problem as follows. 

\textbf{TDC-SL Problem Statement.}
The goal of TDC-SL problem is to learn a condensed synthetic trajectory dataset $\mathcal{D}_{syn}=(\mathcal{S}, \mathbf{Y}^{\mathcal{S}})=(\{tr^{syn}_i\}_{i=1}^{|\mathcal{S}|}, [y_{ij}]_{|\mathcal{S}| \times |\mathcal{S}|})$ from the real training dataset $\mathcal{D}_{real}=(\mathcal{T}_{train}, \mathbf{Y}^{\mathcal{T}_{train}})$, such that the cardinality of $\mathcal{D}_{syn}$ is significantly smaller than that of $\mathcal{D}_{real}$, yet a model trained on $\mathcal{D}_{syn}$ achieves comparable performance to one trained on the original, full training set $\mathcal{D}_{real}$ when evaluated on the test set $\mathcal{D}_{test}=(\mathcal{T}_{test}, \mathbf{Y}^{\mathcal{T}_{test}})$ in terms of trajectory similarity approximation.

Formally, let $\hat{\theta}$ denote the model parameters trained on $\mathcal{D}_{syn}$:
\begin{equation}
    \hat{\theta}=\mathop{\arg\min}\limits_{\theta}{\sum_{(tr^{syn}_i, tr^{syn}_j, y_{ij}) \in \mathcal{D}_{syn}}{\mathscr{l}(tr^{syn}_i, tr^{syn}_j, y_{ij};f_{\theta})}}
\end{equation}
and let $\bar{\theta}$ denote the parameters trained on $\mathcal{D}_{real}$: 
\begin{equation}
    \bar{\theta} = \mathop{\arg\min}\limits_{\theta}{\sum_{(tr_i, tr_j, y_{ij}) \in \mathcal{D}_{real}}{\mathscr{l}(tr_i, tr_j, y_{ij};f_{\theta})}}
\end{equation}
where $tr^{syn}$ is the learned synthetic trajectory. 

The objective is to ensure that the model $f_{\hat{\theta}}$ and the model $f_{\bar{\theta}}$ achieve comparable generalization performance on the test set, which can be expressed as: 
\begin{equation}
    \mathbb{E}[Eval(f_{\hat{\theta}},\mathcal{D}_{test})] \simeq \mathbb{E}[Eval(f_{\bar{\theta}},\mathcal{D}_{test})]
\end{equation}
where $Eval(\cdot, \cdot)$ indicates evaluation metrics including top-k hit ratio (i.e., HR@k) and top-k recall for top-t ground truth (i.e., Recall-t @k) in this paper.


%% file: part3_algorithm.tex
\section{Methodology}\label{sec: algorithm}

We propose a novel framework, termed Trajectory Dataset Condensation (TrajDC), for learning a condensed synthetic dataset from the original training set. This section begins with an overview of the framework, then describes the operational workflow of trajectory dataset condensation, and finally details each constituent component.

\subsection{Overview}

As illustrated in Figure~\ref{fig: overview}, the TrajDC framework comprises three key components. In the following, we briefly introduce each component.

\noindent \textbf{Data-Driven Length Variation (DLV) Module}. 
To enable the length of each trajectory to evolve adaptively during dataset condensation, we design the DLV module. This module allows each trajectory to start from its original length and then update its length according to the condensation loss function. The parameters controlling trajectory length are treated as learnable parameters, similar to the synthetic dataset itself, and are updated during training. This module outputs a binary vector whose leading entries are 1 and trailing entries are 0, thereby explicitly governing the length of each trajectory.

\noindent \textbf{Differentiation-Free Trajectory Augmentation (DFTA) Module}. 
To liberate data augmentation in trajectory dataset condensation from the constraint of requiring differentiable augmentation functions (as in image~\cite{zhao2021datasetaug, cui2023scaling, zhang2023accelerating} and time-series condensation~\cite{liu2024dataset}), we propose the DFTA module. This module allows existing trajectory-specific augmentation, which are mostly non-differentiable, to be directly applied, thereby yielding more informative condensed trajectories. By leveraging InfoNCE~\cite{oord2018representation}, this module can propagate loss signals derived from augmented trajectories back to the synthetic data without relying on gradient flow through the augmentation functions.

\noindent \textbf{Length-Constrained Parameter Matching (LCPM) Module}. 
To explicitly control the length characteristics of the condensed trajectory dataset, we incorporate a lightweight regularization term into the parameter matching objective, thereby coupling length control with multi-step parameter matching in the proposed LCPM module.
This design allows trajectory length to be guided in a principled manner during optimization, without altering the overall condensation framework.
Through rigorous mathematical derivation, we demonstrate that this module can flexibly control the length distribution of the condensed dataset by setting only two key hyperparameters: the regularization coefficient $\lambda$ and the trajectory length scaling factor $m_s$.

\subsection{Operational Workflow}
We now describe how the three components of TrajDC interact during the condensation process.
The entire data condensation procedure consists of two main stages: \textit{Expert Track Training} (referred to as expert trajectory training in previous work~\cite{zhao2023dataset, liu2024dataset, miao2024less}) and \textit{Dataset Distilling}.

\subsubsection{Expert Track Training}
We first train the same model architecture \(f(\cdot)\) multiple times using the full, real training set, obtaining several model instances. For each model instance, we record its parameter snapshots at each epoch, forming a single track, which is denoted as $\bar{\Theta} = \{\bar{\theta}_t\}_{t=0}^{T}$, where $T$ is the maximum number of epochs. The set of expert tracks is denoted as $\{ \bar{\Theta}^{(i)} \}_{i=0}^{N_e}$, where $N_e$ is the number of expert tracks in the set.


\begin{algorithm}[!t]
\caption{Dataset Distilling}
\label{alg:trajectory_matching}
\begin{algorithmic}[1]
\small
\REQUIRE 
    $\{ \bar{\Theta}^{(i)} \}_{i=0}^{N_e}$: The set of expert tracks trained on $\mathcal{D}_{real}$;\\
    $M$: \# of epochs between starting and target expert params; \\
    $N$: \# of training steps; \\
    $\mathcal{A}$: Augmentation function; \\
    $T^+ < T$: Maximum start epoch.
\ENSURE Distilled data $\mathcal{D}_{syn}$
\STATE Initialize distilled data $\mathcal{D}_{syn} \sim \mathcal{D}_{real}$
\STATE Initialize length control params by DLV module: $\mathbf{K} = DLV(\mathcal{D}_{real})$ (Sec.~\ref{subsubsec:initialization})
\FOR{each distillation step}
    \STATE $\triangleright$ Sample an expert track: $\{\bar{\theta}_t\}_{t=0}^{T} \sim \{ \bar{\Theta}^{(i)} \}_{i=0}^{N_e}$
    \STATE $\triangleright$ Choose random start epoch: $t \leq T^+$
    \STATE $\triangleright$ Initialize model params: $\hat{\theta}_t := \bar{\theta}_t$
    \FOR{the i-th training step}
        \STATE $\triangleright$ Get length mask matrix by DLV module: $\mathbf{M}=DLV(\mathbf{K})$ (Sec.~\ref{subsubsec:forward})
        \STATE $\triangleright$ Sample a mini-batch of synthetic trajectories and get their corresponding binary mask vectors:
        \STATE \quad $b_{t+i} \sim \mathcal{D}_{syn}$; $\mathbf{M}_{b} \sim \mathbf{M}$
        \STATE $\triangleright$ Get the length-adjusted trajectories and the augmented trajectories:
        \STATE \quad $S_i = b_{t+i} \cdot \mathbf{M}_b$; $S_i^{aug} = \mathcal{A}(S_i)$
        \STATE $\triangleright$ Update model by DFTA module (Sec.~\ref{subsubsec: DLTM}):
        \STATE \quad $\hat{\theta}_{t+i+1}
        = DLTM(S_i, S_i^{aug})$
    \ENDFOR
    \STATE $\triangleright$ Compute long-term parameter matching loss and regularization term by LCPM module (Sec.~\ref{sec: LCPM}):
    \STATE \quad $\mathcal{L}_{LTPM}, \mathcal{L}_{LC} = LTPM(\hat{\theta}_{t+N}, \bar{\theta}_{t+M}, \mathbf{K})$
    \STATE $\triangleright$ Update $\mathcal{D}_{syn}$ and $\mathbf{K}$ by DLV module (Sec.~\ref{subsubsec:backward})
\ENDFOR
\STATE \textbf{return} $\mathcal{D}_{syn}$
\end{algorithmic}
\end{algorithm}

\subsubsection{Dataset Distilling}
The overall dataset distilling process consists of one initialization step followed by multiple distillation steps, as shown in Alg.~\ref{alg:trajectory_matching}. The number of distillation steps is controlled by a hyperparameter, and each distillation step updates the synthetic dataset once. Within each distillation step, the loss for updating synthetic trajectories is computed after $N$ training steps.
\begin{itemize}
    \item During the initialization step of the synthetic dataset $\mathcal{D}_{syn}$, we randomly select $n$ trajectories and their corresponding distance matrices from $\mathcal{D}_{train}$ and use them as the initial $\mathcal{D}_{syn}$ and the length control parameter $\mathbf{K}$.
    \item At each distillation step, we randomly select one expert track \(\{\bar{\theta}_t\}_{t=0}^{T}\) and a starting epoch \(t\). This gives us a training pair for distilling \(\mathcal{D}_{syn}\), i.e., the trained model parameters \(\bar{\theta}_t\) and \(\bar{\theta}_{t+M}\) at epochs \(t\) and \(t+M\), respectively. The objective is to train a model starting from \(f_{\hat{\theta}_t} = f_{\bar{\theta}_t}\) on \(\mathcal{D}_{syn}\) for \(N\) steps, such that the resulting model \(f_{\hat{\theta}_{t+N}}\) closely matches the target model \(f_{\bar{\theta}_{t+M}}\)~\cite{cazenavette2022dataset}. The long-term parameter matching loss \(\mathcal{L}_{LTPM}\) between them and the regularization term $\mathcal{L}_{LC}$ of the length control parameters $\mathbf{K}$ are both computed via the LCPM module to update synthetic trajectories $\mathcal{S}$ and $\mathbf{K}$. Here, \(N\) and \(M\) are hyperparameters. 
    \item At the \(i\)-th training step, a batch of randomly sampled synthetic trajectories from \(\mathcal{D}_{syn}\) is firstly element-wise multiplied with their corresponding binary mask vectors from the DLV module's output matrix \(\mathbf{M}\), producing length-adjusted trajectories \(\mathcal{S}_i\). These are then augmented using arbitrary trajectory-specific augmentation strategies to obtain augmented trajectories \(\mathcal{S}_i^{aug}\). Both \(\mathcal{S}_i\) and \(\mathcal{S}_i^{aug}\) are fed into the current model \(f_{\hat{\theta}_{t+i}}\) and trained using the DFTA module's \textit{Dual-Loss Train Module} (DLTM) to get the updated model \(f_{\hat{\theta}_{t+i+1}}\). The augmentation strategy used here must match the one applied in the expert track training phase.
\end{itemize}

\subsection{Data-Driven Length Variation}
\label{subsec:dlv}

The Data-Driven Length Variation (DLV) module is designed to adaptively adjust the length of each synthetic trajectory during the condensation process. Next, we detail the forward and backward processes of the DLV module, as well as the parameter initialization strategy.

\subsubsection{Forward Process (Length-Controlled Mask Generation)}
\label{subsubsec:forward}
Let $\mathbf{K} \in \mathbb{R}^{n \times m}$ denote the learnable length parameters, where $n$ is the number of synthetic trajectories and $m$ is the pre-defined maximum trajectory length. The forward pass generates a binary mask matrix $\mathbf{M} \in \{0,1\}^{n \times m}$ that determines the valid length of each synthetic trajectory. This process of the i-th synthetic trajectory involves three steps: 

\textbf{Length Distribution.} We apply the softmax function along the last dimension to $\mathbf{K}$ to obtain a probability matrix $\mathbf{P} \in \mathbb{R}^{n \times m}$, where each row $\mathbf{P}_i$ represents a probability distribution over possible lengths for the $i$-th synthetic trajectory:
\begin{equation}
\mathbf{P}_i = {softmax}(\mathbf{K}_i)
\end{equation}

\textbf{Expected Length \& Discrete Length.} The expected length for each trajectory is computed as the expectation over the length distribution:
\begin{equation}
    E_i = \sum_{j=1}^{m} j \cdot \mathbf{P}_{ij}, \quad i=1,\dots,n.
\end{equation}
The rounding operation is then applied to $\mathbf{E}$ to obtain the discrete target length $\mathbf{L} \in \mathbb{Z}^n$.

\textbf{Binary Mask Generation.} For each trajectory $i$, a binary row mask vector $\mathbf{M}_i \in \{0,1\}^{1 \times m}$ is generated such that the first $L_i$ elements are 1 and the remaining are 0. Formally,
\begin{equation}
    \mathbf{M}_{ij} = 
    \begin{cases}
        1, & \text{if } j \leq L_i, \\
        0, & \text{otherwise}.
    \end{cases}
\end{equation}
Now, by performing the dot product between $\mathbf{M}$ and $\mathcal{S}$, we can control the length of each synthetic trajectory.

\subsubsection{Backward Process (Gradient Approximation via STE)}
\label{subsubsec:backward}
The gradient chain with respect to $\mathbf{K}$ from $\mathcal{L}_{LTPM}$ (see Section~\ref{sec:long-term-parameter-matching}) is:
\begin{equation}
    \frac{\partial \mathcal{L}_{LTPM}}{\partial \mathbf{K}} = \frac{\partial \mathcal{L}_{LTPM}}{\partial \mathbf{M}} \cdot \frac{\partial \mathbf{M}}{\partial \mathbf{E}} \cdot \frac{\partial \mathbf{E}}{\partial \mathbf{P}} \cdot \frac{\partial \mathbf{P}}{\partial \mathbf{K}}
\end{equation}
We can easily find that $\frac{\partial \mathcal{L}_{LTPM}}{\partial \mathbf{M}}$ is computed automatically by PyTorch's autograd and the Jacobian of $\frac{\partial \mathbf{E}}{\partial \mathbf{P}}$ is straightforward because $E_i$ is a linear combination of $\mathbf{P}_i$:
\begin{equation}
    \frac{\partial \mathbf{E}_i}{\partial \mathbf{P}_{ij}} = j
\end{equation}
Therefore, the difficulty lies in the calculation of the other two terms. We give the related analysis and their solution as follows: 

\textbf{The calculation of $\frac{\partial \mathbf{P}}{\partial \mathbf{K}}$.} 
If $\frac{\partial \mathbf{P}}{\partial \mathbf{K}}$ is computed directly by automatic differentiation in PyTorch, the optimization of $\mathbf{K}$ will suffer from gradient vanishing. To understand why, consider the length probability distribution of the $c$-th synthetic trajectory, \( \mathbf{P}_c = [P_{c1}, P_{c2}, \cdots, P_{cm}]^\top = \mathrm{softmax}(\mathbf{K}_c) \). In this case, each entry of the softmax Jacobian contains products of probabilities, such as $-P_{ci}P_{cj}$ and $P_{ci}(1-P_{ci})$. When these probabilities are small or become saturated, the corresponding Jacobian entries can be extremely small, causing the gradients backpropagated to $\mathbf{K}_c$ to diminish significantly. As a result, the length control parameters $\mathbf{K}$ become difficult to optimize effectively. To address this issue, we adopt the vanilla straight-through estimator (STE)~\cite{bengio2013estimating} and simply set $\frac{\partial \mathbf{P}}{\partial \mathbf{K}} = 1$, which enables stable gradient propagation to $\mathbf{K}$.


\textbf{The calculation of $\frac{\partial \mathbf{M}}{\partial \mathbf{E}}$.} We can observe that this backward pass requires propagating gradients through the non-differentiable mask generation step. To deal with this problem, the vanilla STE can be adopted to approximate the gradients. 

The vanilla STE simply sets $\partial \mathbf{M} / {\partial \mathbf{E}} = 1$, thereby allowing gradients to back-propagate for parameter updates:
\begin{equation}\label{eq: ste_local}
    \begin{aligned}
        STE_{local}: \frac{\partial \mathcal{L}_{LTPM}}{\partial \mathbf{K}_{ij}} 
        &= \frac{\partial \mathcal{L}_{LTPM}}{\partial \mathbf{M}_{ij}} \cdot 1 \cdot j \cdot 1 \\
        &= j \cdot \frac{\partial \mathcal{L}_{LTPM}}{\partial \mathbf{M}_{ij}} 
    \end{aligned}
\end{equation}

However, this method overlooks a structural dependency. The parameter vector $\mathbf{K}_i$ influences the entire binary mask $\mathbf{M}_i$ through a single scalar $E_i$, rather than each scalar $K_{ij}$ directly controlling $M_{ij}$. Thus, $STE_{local}$ does not align with the actual forward pass, often leading to nearly stagnant trajectory lengths, i.e., increases in some elements of $\mathbf{K}_i$ are offset by decreases in others, leaving $E_i$ almost unchanged.

To address this, we propose the a modified STE method: 
\begin{equation}
    \begin{aligned}
    STE_{global}: \frac{\partial \mathcal{L}_{LTPM}}{\partial \mathbf{K}_{ij}} 
    &= (\sum_{c=1}^{m}{\frac{\partial \mathcal{L}_{LTPM}}{\partial \mathbf{M}_{ic}}}) \cdot j \cdot 1  \\
    &= j \cdot \sum_{c=1}^{m}{\frac{\partial \mathcal{L}_{LTPM}}{\partial \mathbf{M}_{ic}}}
    \end{aligned}
\end{equation}
This formulation ensures that each scalar gradient contributes to the overall update. However, this method will cause the gradient of all the scalars of $\mathbf{K}_i$ to be the same.
In order to preserve element-wise sensitively, we combine these two terms as the final STE:
\begin{equation}
\label{eq:ste_local_global}
    STE_{local + global}: \frac{\partial \mathcal{L}_{LTPM}}{\partial \mathbf{K}_{ij}} = j \cdot (\sum_{c=1}^{m}{\frac{\partial \mathcal{L}_{LTPM}}{\partial \mathbf{M}_{ic}}} + \frac{\partial \mathcal{L}_{LTPM}}{\partial \mathbf{M}_{ij}})
\end{equation}

\subsubsection{Parameter Initialization (a Distance-Aware Laplace Prior)}
\label{subsubsec:initialization}
To encourage the length of each synthetic trajectory to begin learning from a meaningful starting point (i.e., the length of the corresponding real trajectory), we initialize the length parameters $\mathbf{K}$ using a distance-aware prior based on the Laplace distribution. This strategy provides a principled starting length distribution centered on the original trajectory lengths, from which the model can then adaptively evolve.

Recall the probability density function of the Laplace distribution:
\begin{equation}
    f(x \mid \mu, b) = \frac{1}{2b} \exp\left( -\frac{|x - \mu|}{b} \right),
\end{equation}
where \(\mu\) is the location parameter and \(b > 0\) is the scale parameter controlling the dispersion. Taking the logarithm of both sides yields:
\begin{equation}\label{eq: laplace distribution}
    \log f(x \mid \mu, b) = -\frac{|x - \mu|}{b} - \log(2b).
\end{equation}
We construct the initial logits \(\mathbf{K}_i^{(0)}\) to mirror the log-probability structure of this distribution. For the \(i\)-th synthetic trajectory, let \(\mu_i\) denote the length of its corresponding real trajectory in the original dataset. Then we define a position vector \(\mathbf{x} = [1, 2, \dots, m]^\top\) representing all possible length indices. The initialization is then computed as:
\begin{equation}
\mathbf{K}_i^{(0)} = -\frac{|\mathbf{x} - \mu_i|}{b \cdot m_s}.
\end{equation}

In this formulation:
\begin{itemize}[leftmargin=*]
    \item The term \(|\mathbf{x} - \mu_i|\) calculates the absolute distance between each candidate length and the target length \(\mu_i\).
    \item Division by the trajectory length scaling factor $m_s$ performs length normalization.
    \item Division by the scale parameter \(b\) controls the sharpness of the resulting distribution. A smaller \(b\) value produces a more sharply peaked distribution.
    \item The constant term \(-\log(2b)\) from the log-Laplace distribution is omitted. This is because it acts as a common additive constant to all logits, which cancels out entirely during the subsequent softmax normalization step.
\end{itemize}

After applying the softmax function, the length probability for the \(i\)-th trajectory is given by:
\begin{equation}
\mathbf{P}_{ij} = \frac{\exp\left(K_{ij}^{(0)}\right)}{\sum_{c=1}^{m} \exp\left(K_{ic}^{(0)}\right)} = \frac{\exp\left(-\frac{|j - \mu_i|}{b \cdot m_s}\right)}{\sum_{c=1}^{m} \exp\left(-\frac{|c - \mu_i|}{b \cdot m_s}\right)}.
\end{equation}
The resulting probability vector \(\mathbf{P}_i\) closely approximates a discrete Laplace distribution centered at \(\mu_i\).



\noindent\textbf{Mathematical Property of the Scale Parameter \(b\).}
The scale parameter \(b\) offers precise control over the concentration of the initialized length distribution. This can be formally observed by analyzing the expected length \(E_i\):
\begin{equation} \label{eq: E_i_full}
    E_i = \sum_{j=1}^{m} j \cdot \mathbf{P}_{ij} = \frac{\sum_{j=1}^{m} j \cdot \exp\left(-\frac{|j - \mu_i|}{b \cdot m_s}\right)}{\sum_{c=1}^{m} \exp\left(-\frac{|c - \mu_i|}{b \cdot m_s}\right)}.
\end{equation}

Consider the limiting behavior when \(b \to 0^+\):
\begin{equation}\label{eq: lim_b}
   \lim_{b \to 0^+} \exp\left(-\frac{|j - \mu_i|}{b \cdot m_s}\right) =
\begin{cases}
1, & \text{if } j = \mu_i, \\
0, & \text{if } j \neq \mu_i.
\end{cases} 
\end{equation} 

Substituting Eq.~\ref{eq: lim_b} into Eq.~\ref{eq: E_i_full} yields:
\begin{equation}
\lim_{b \to 0^+} E_i = \frac{\mu_i \cdot 1}{1} = \mu_i.
\end{equation}

This limit demonstrates that by setting a sufficiently small \(b\), the initialized distribution becomes sharply concentrated around the real length \(\mu_i\). Consequently, the initial sampled length \(L_i\) will be very close to \(\mu_i\), providing a strong and semantically meaningful starting point that directly anchors the length learning process to the characteristics of the real data. In practice, we find empirically that with $b=0.03$ and $m_s=m$, the initialized $\mathbf{K}$ can generate lengths that closely match the actual lengths of the trajectories.


\subsection{Differentiation-Free Trajectory Augmentation}
The Differentiation-Free Trajectory Augmentation (DFTA) module is designed to leverage data augmentation for synthesizing more informative condensed trajectories, so that the model trained on the condensed dataset can achieve more satisfactory performance. In this section, we first explain why \textit{the Differentiable Training Paradigms} (DTP)  of data augmentation in image and time-series dataset condensation cannot be directly applied to trajectory data. Subsequently, we detail how our proposed Dual-Loss Train Module addressed this challenge.

\subsubsection{From Gradient-Dependent to Gradient-Free Augmentation}

\begin{figure}[t]
\begin{center}
\subfigure[the DTP of Previous Studies]{
\includegraphics[scale = 0.43]{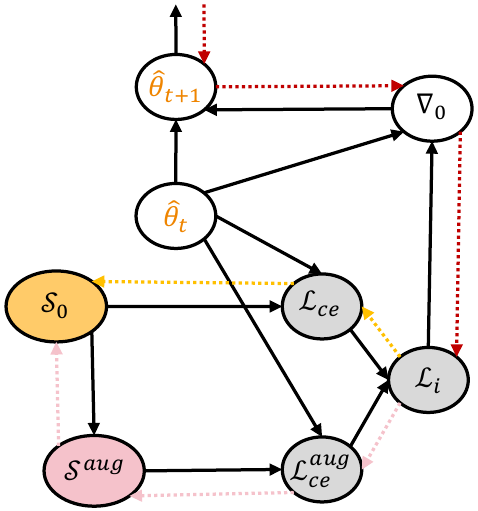}\label{fig: computation_graph_previous}
}
\subfigure[the proposed DFTP]{
\includegraphics[scale = 0.43]{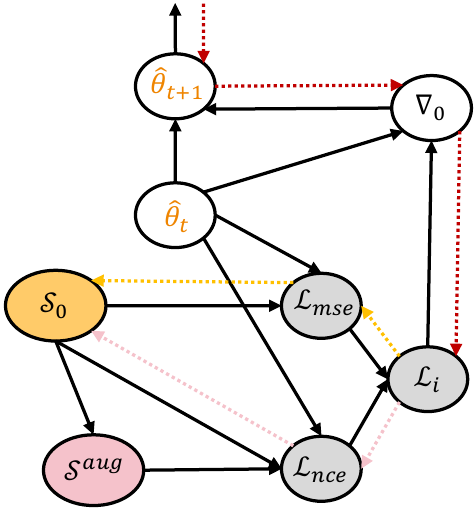}\label{fig: computation_graph_ours}
}
\vspace{-0.1cm}
\caption{The simplified computation graphs of the training paradigm used in image and time-series dataset condensation and the proposed DFTP}
\vspace{-0.4cm}
\end{center}
\end{figure}

To elucidate the distinction between DTP and our proposal, we present simplified computation graphs for the 0-th training step of a distillation step for both paradigms, as shown in Figure~\ref{fig: computation_graph_previous} and Figure~\ref{fig: computation_graph_ours}. In both of them, solid black arrows indicate the forward pass, while orange and pink dashed arrows indicate the raw-data-related and augmented-data-related gradient flow paths for updating $\mathcal{S}$, respectively. The maroon dashed arrows denote their shared gradient back propagation paths.

In image and time-series dataset condensation, data augmentation is commonly integrated into the dataset distillation process for classification tasks~\cite{zhao2021datasetaug, cazenavette2022dataset, zhao2023dataset, liu2024dataset}. As shown in Figure~\ref{fig: computation_graph_previous}, a batch of synthetic data \(\mathcal{S}_0\) is processed by an augmentation function \(f^{aug}(\cdot)\) to yield augmented data  \(\mathcal{S}_{0}^{aug}\). \(\mathcal{S}_{0}^{aug}\) and \(\mathcal{S}_0\) share the same class label, so that the cross-entropy loss therefore be directly applied to both to train the model. During backpropagation, the gradients associated with the augmented data must flow back to the original synthetic data \(\mathcal{S}_0\) through \(f^{aug}(\cdot)\). Consequently, \(f^{aug}(\cdot)\) must be differentiable.

However, DTP is not suitable for trajectory similarity learning. First, trajectory similarity learning is a regression task. The augmented trajectories \(\mathcal{S}_{0}^{aug}\) and its raw trajectories \(\mathcal{S}_0\) do not share the same similarity, and calculating such similarities is time-consuming~\cite{chang2024efficiency}. Second, trajectory-specific augmentations often involve complex spatiotemporal transformations (e.g., mask, compression, point dropping, rotation, warping), which are typically non-differentiable. 
As a result, it is difficult to propagate gradient back to condensed data through the augmentation operation. 

To overcome these limitations, we propose a Differentiable-Free Training Paradigm (DFTP). Its simplified computation graph is shown in Figure~\ref{fig: computation_graph_ours}. A batch of synthetic raw trajectories \(\mathcal{S}_0\) is augmented using an arbitrary (without differentiability requirement) trajectory augmentation function to obtain \(\mathcal{S}_{0}^{aug}\). 
We then train the model using a combined loss: an InfoNCE loss \(\mathcal{L}_{nce}\) computed from both \(\mathcal{S}_0\) and \(\mathcal{S}_{0}^{aug}\), and an MSE loss \(\mathcal{L}_{mse}\) computed from \(\mathcal{S}_0\) alone. This design allows the gradient information associated with the augmented data to be propagated directly back to \(\mathcal{S}_0\) via \(\mathcal{L}_{nce}\), effectively bypassing the requirement for the augmentation function itself to be differentiable.

\subsubsection{Dual-Loss Train Module}\label{subsubsec: DLTM}
We now detail the workflow of the Dual-Loss Train Module (DLTM). At the \(i\)-th training step within a distillation step, a batch of length-adjusted synthetic raw trajectories \(\mathcal{S}_i\) and their augmented counterparts \(\mathcal{S}_{i}^{aug}\) are encoded by the model \(f_{\hat{\theta}_{t+i}}\) to produce their corresponding trajectory embeddings \(\mathbf{V}, \mathbf{V}' \in \mathbb{R}^{n \times d}\).

We consider the embedding \(\mathbf{v}\) of a raw trajectory and the embedding \(\mathbf{v}'\) of its augmented version as a pair of positive samples, as they originate from the same trajectory and should be similar in the embedding space. The embedding \(\mathbf{v}\) is treated as a negative sample when paired with the augmented embeddings \(\mathbf{v}^-_j\) from other raw trajectories. The InfoNCE loss \(\mathcal{L}_{nce}\) aims to maximize the agreement between positive pairs and the discrepancy between negative pairs:
\begin{equation}
\mathcal{L}_{nce}
= -\log
\frac{\exp(s^+)}
{\exp(s^+) + \sum_{j=1}^{|\mathcal{Q}_{neg}|} \exp(s^-_j)}
\end{equation}
where $s^+ = \cos(\mathbf{v}, \mathbf{v}')/\tau$ and $s^-_j = \cos(\mathbf{v}, \mathbf{v}^-_j)/\tau$. Here, \(\cos\) denotes cosine similarity and \(\tau\) is a temperature parameter.

The MSE loss \(\mathcal{L}_{mse}\) is calculated according to Eq.~\ref{eq: mse_loss}. The total loss for a training step is a weighted combination:
\begin{equation}
        \mathcal{L}_i = \mathcal{L}_{mse} + \lambda_{nce} \cdot \mathcal{L}_{nce}.
\end{equation}

\subsection{Length-Constrained Parameter Matching}\label{sec: LCPM}
The Length-Constrained Parameter Matching (LCPM) module is designed to firstly calculate the losses of the synthetic dataset $\mathcal{S}$ and the length parameters $\mathbf{K}$ so that both of them can be updated as trainable parameters, and secondly to add a regularization term $\mathcal{L}_{LC}$ of $\mathbf{K}$ to the long-term parameter matching loss $\mathcal{L}_{LTPM}$ to control the length distribution of $\mathcal{S}$. In this section, we introduce how to realize the two goals above in sequence. 

\subsubsection{Long-Term Parameter Matching}
\label{sec:long-term-parameter-matching}
The aim of this module is to make $f_{\hat{\theta}_{t+N}}$ and $f_{\bar{\theta}_{t+M}}$ as similar as possible, where $f_{\bar{\theta}_{t+M}}$ is the model trained on $\mathcal{D}_{real}$ for $M$ epochs from model $f_{\bar{\theta}_{t}}$, and $f_{\hat{\theta}_{t+N}}$ is the model trained on $\mathcal{D}_{syn}$ for $N$ steps from model $f_{\hat{\theta}_{t}}=f_{\bar{\theta}_{t}}$~\cite{cazenavette2022dataset}. So we use the normalized squared error between parameters $\hat{\theta}_{t+N}$ and target parameters $\bar{\theta}_{t+M}$ as the loss to train $\mathcal{S}$ and $\mathbf{K}$: 
\begin{equation}
        \mathcal{L}_{LTPM} = \frac{\Vert \hat{\theta}_{t+N} - \bar{\theta}_{t+M} \Vert^2_2}{\Vert \bar{\theta}_{t} - \bar{\theta}_{t+M} \Vert_2^2}
\end{equation}

\subsubsection{Length-Constrained Regularization}
In addition to allowing the length of the synthetic trajectories in dataset $\mathcal{D}_{\text{syn}}$ to adaptively change, we provide explicit control over it.
The goal of this module is to flexibly control the length distribution of $\mathcal{D}_{syn}$ by a simple but effective regularization term $\mathcal{L}_{LC}$ of $\mathbf{K}$:
\begin{equation}
    \mathcal{L}_{LC} = \frac{1}{n} \sum_{i=1}^{n}{\Vert \mathbf{K}_i \Vert_2} = \frac{1}{n} \sum_{i=1}^{n}{\sqrt{\sum_{j=1}^{m}{\mathbf{K}^2_{ij}}}},
\end{equation}
where $\mathbf{K}_i \in \mathbb{R}^m$ is the vector of length parameters of the i-th synthetic trajectory. We use the weighted combination of $\mathcal{L}_{LTPM}$ and $\mathcal{L}_{LC}$ as the final loss for updating $\mathcal{S}$ and $\mathbf{K}$:  
\begin{equation}
    \mathcal{L} = \mathcal{L}_{LTPM} + \lambda \cdot \mathcal{L}_{LC},
\end{equation}
where $\lambda$ is the regularization coefficient. 

In implementation, since PyTorch's autograd cannot directly compute $\partial \mathbf{M} / \partial \mathbf{E}$, we need to manually combine the gradient components in the STE code function:
\begin{equation}\label{eq: gradient_l_lc}
    \begin{aligned}
	\frac{\partial \mathcal{L}}{\partial \mathbf{K}_{ij}} &= \frac{\partial \mathcal{L}_{LTPM}}{\partial \mathbf{K}_{ij}} + \lambda \cdot \frac{\partial \mathcal{L}_{LC}}{\partial \mathbf{K}_{ij}} \\
	&= \frac{\partial \mathcal{L}_{LTPM}}{\partial \mathbf{K}_{ij}} + \frac{\lambda \cdot \mathbf{K}_{ij}}{n \cdot \Vert \mathbf{K}_i \Vert_2}\\
	&= \frac{\partial \mathcal{L}_{LTPM}}{\partial \mathbf{K}_{ij}} + \frac{\lambda \cdot \mathbf{K}_{ij}}{n \cdot \sqrt{\sum_{j=1}^m{\mathbf{K}_{ij}^2}}}
\end{aligned}
\end{equation}

Next, we theoretically demonstrate the effect of $\mathcal{L}_{LC}$ and how to control the length of the condensed trajectories $\mathcal{S}$ by setting suitable regularization coefficient $\lambda$ ($\lambda > 0$) and the trajectory length scaling factor $m_s$ ($m_s > 0$).
Specifically, We have the following lemma.

\begin{lemma} \label{lem: length}
    Given the learning rate $\eta$ ($\eta > 0$) of $\mathbf{K}$, the value of $\mathbf{K}$ after $t$ updates denoted by $\mathbf{K}^{(t)}$, and the length of the original real trajectory corresponding to the $i$-th synthetic trajectory denoted by $\mu_i$, if $1 - \frac{\eta \lambda}{n \Vert \mathbf{K}_i^{(0)} \Vert_2} \in (0, 1)$, then the use of the regularization term $\lambda \cdot \mathcal{L}_{LC}$ makes the expected length of the $i$-th synthetic trajectory $E_i$ to gradually approach $\frac{m_s+1}{2}$, and a larger $\lambda$ results in faster approaching.
\end{lemma}

\begin{proof}
    Only consider the influence of the regularization term \(\lambda \cdot \mathcal{L}_{LC}\) on \(\mathbf{K}_i\), from Eq.~\ref{eq: gradient_l_lc} we have
    \begin{equation}
    \frac{\lambda \cdot \partial \mathcal{L}_{LC}}{\partial \mathbf{K}_{ij}} = \frac{\lambda \cdot \mathbf{K}_{ij}}{n \cdot \Vert \mathbf{K}_i \Vert_2}.
    \end{equation}
    Therefore, the iterative update rule for \(\mathbf{K}_{ij}\) is:
    \begin{equation}
        \begin{aligned}
        \mathbf{K}_{ij}^{(t+1)} &= \mathbf{K}_{ij}^{(t)} - \frac{\eta \cdot\lambda \cdot \mathbf{K}^{(t)}_{ij}}{n \cdot \Vert \mathbf{K}^{(t)}_i \Vert_2} \\
        &= \left(1 - \frac{\eta \cdot\lambda}{n \cdot \Vert \mathbf{K}^{(t)}_i \Vert_2}\right) \cdot \mathbf{K}_{ij}^{(t)}.
        \end{aligned}
    \end{equation}
    Let \(c_t = 1 - \frac{\eta \cdot\lambda}{n \cdot \Vert \mathbf{K}^{(t)}_i \Vert_2}\). Then,
    \begin{equation}
    \Vert \mathbf{K}^{(t+1)}_i \Vert_2 = \vert c_t \vert \cdot \Vert \mathbf{K}^{(t)}_i \Vert_2.
    \end{equation}
    If \(0 < c_t < 1\), during this iteration we have
    \begin{equation}
    \Vert \mathbf{K}^{(t+1)}_i \Vert_2 = \Vert \mathbf{K}^{(t)}_i \Vert_2 - \frac{\eta \cdot \lambda}{n},
    \end{equation}
    meaning that \(\Vert \mathbf{K}_i \Vert_2\) decreases while still satisfying \(0 < c_{t+1} < 1\). Consequently, once \(0 < c_t < 1\) holds, in each subsequent iteration every element of \(\mathbf{K}_i\) will be scaled down by the same factor \(c_t\), and \(\Vert \mathbf{K}_i \Vert_2\) will decrease by \(\frac{\eta \cdot \lambda}{n}\) per step until \(\Vert \mathbf{K}^{(t)}_i \Vert_2 \in (0, \frac{\eta \cdot \lambda}{n}]\).
    
    At this point:
    \begin{itemize}
        \item If \(\Vert \mathbf{K}^{(t)}_i \Vert_2 = \frac{\eta \cdot \lambda}{n}\), then \(\Vert \mathbf{K}^{(t+1)}_i \Vert_2 = 0\), \(\mathcal{L}_{LC}=0\), and the regularization term ceases to have an effect. In this case, \(\mathbf{K}_i\) becomes the zero vector, and we obtain \(E_i = \frac{m_s+1}{2}\).
        \item If \(0 < \Vert \mathbf{K}^{(t)}_i \Vert_2 < \frac{\eta \cdot \lambda}{n}\), it is straightforward to show that \(\Vert \mathbf{K}^{(t+1)}_i \Vert_2 = \frac{\eta \cdot \lambda}{n} - \Vert \mathbf{K}^{(t)}_i \Vert_2 \in (0, \frac{\eta \cdot \lambda}{n})\). Thereafter, \(\Vert \mathbf{K}_i \Vert_2\) will remain within the interval \((0, \frac{\eta \cdot \lambda}{n})\).
    
    \end{itemize}
    
    Prior to entering \(\Vert \mathbf{K}^{(t)}_i \Vert_2 \in (0, \frac{\eta \cdot \lambda}{n}]\), since every element of \(\mathbf{K}_i\) is scaled down proportionally by the same factor \(c_t\), the resulting length distribution \(\mathbf{P}_i\) after softmax approaches a uniform distribution gradually. This drives \(E_i\) toward \(\frac{m_s+1}{2}\). And the rate of approaching is proportional to $\frac{\eta \cdot \lambda}{n}$. Once \(\Vert \mathbf{K}^{(t)}_i \Vert_2\) enters \((0, \frac{\eta \cdot \lambda}{n}]\), \(E_i\) will subsequently fluctuate near \(\frac{m_s+1}{2}\).
\end{proof}

According to Lemma~\ref{lem: length}, to ensure that the lengths of $\mathcal{S}$ vary adaptively while approaching $\frac{m_s+1}{2}$, we only need to compute $\mathop{\min}\limits_{i} \Vert \mathbf{K}_i^{(0)} \Vert_2$ and then choose appropriate $\eta$ and $\lambda$ such that
\begin{equation}
    \eta \lambda < n \min_i \|\mathbf{K}_i^{(0)}\|_2
\end{equation}
The reason is that the smallest $\|\mathbf{K}_i^{(0)}\|_2$ yields the most restrictive case in Lemma~\ref{lem: length}, and all larger values will automatically satisfy the same condition.

%% file: part4_experiment.tex
\section{Experiments}\label{sec:exp}

\subsection{Experimental Setup}

\textbf{Datasets.}
To verify the effectiveness of our proposed framework, we conduct experiments on three real-world trajectory datasets, i.e., Porto, T-Drive~\cite{yuan2012discovering}, and Geolife~\cite{zheng2010geolife}. Porto and T-Drive contain taxi trajectories collected in Porto and Beijing, respectively, while Geolife contains individual movement trajectories collected from GPS devices. These datasets differ in scale, trajectory length distribution, sampling density, and movement patterns, providing a comprehensive evaluation of trajectory similarity learning methods.

We preprocess the datasets following standard practice in prior trajectory similarity learning studies~\cite{yang2024simformer,yao2019computing}. For Porto and Geolife, we remove trajectories that are excessively short or long, or located too far from the central city area. Specifically, trajectories with fewer than 10 points or more than 200 points are filtered out. For T-Drive, which mainly consists of long-term continuously tracked taxi trajectories, we first segment the raw trajectories into trips and then apply the same filtering procedure. After preprocessing, we randomly sample 10,000 trajectories from each dataset to construct training, validation, and test sets, due to the high computational cost of pairwise ground-truth distance calculation. All datasets are split into training, validation, and test sets with a ratio of 3:1:6. Note that we only use the training set to generate the condensed dataset. Table~\ref{tab:statistic} summarizes the dataset statistics.

\begin{table}[!t]
\centering
\caption{Dataset statistics}
\vspace{-0.2cm}
\label{tab:statistic}
\label{tab:dataset_statistics}
\begin{tabular}{l|ccccc}
\hline
\textbf{Dataset} & \textbf{Porto} & \textbf{T-Drive} & \textbf{Geolife} \\
\hline
Source & Taxi & Taxi & Human \\
Objects & 442 & 10,357 & 182 \\
Len. range & [10, 200] & [10, 200] & [10, 200] \\
Lon. range & [-9.0, -7.9] & [115.9, 117.0] & [115.9, 117.0] \\
Lat. range & [40.7, 41.8] & [39.6, 40.7] & [39.6, 40.7] \\
Trajs. & 599,632 & 15,314 & 11,169 \\
Avg. len. & 49.86 & 69.99 & 76.73 \\
\hline
\end{tabular}
\vspace{-0.2cm}
\end{table}

\begin{table*}[!t]
\vspace{-0.3cm}
\caption{Overall performance comparison on three datasets}\label{tab: Comparison}
\vspace{-0.6cm}
\begin{center}
\resizebox{\linewidth}{!}{
\begin{tabular}{c|c|c c c c|c c c c|c c c c}
\hline
\multirow{2}{*}{\textbf{Datasets}} & \multirow{2}{*}{\textbf{Methods}} & \multicolumn{4}{c|}{\textbf{Top-k Similarity Search@DTW}} & \multicolumn{4}{c|}{\textbf{Top-k Similarity Search@Hausdorff}} & \multicolumn{4}{c}{\textbf{Top-k Similarity Search@Fr\'echet}}\\
\cline{3-6}
\cline{7-10}
\cline{11-14}
 & & HR@1 & HR@10 & HR@50 & R10@50 & HR@1 & HR@10 & HR@50 & R10@50 & HR@1 & HR@10 & HR@50 & R10@50 \\
\hline
\multirow{10}{*}{Porto} & Random & 0.2450 & 0.3648 & 0.4341 & 0.7497 & 0.3103 & 0.4827 & 0.5930 & 0.8730 & 0.2527 & 0.3537 & 0.4091 & 0.7554 \\
& K-Center & 0.2520 & 0.3689 & 0.4346 & 0.7478 & 0.3212 & 0.4946 & 0.6020 & 0.8718 & 0.2447 & 0.3520 & 0.4107 & 0.7547  \\
& Herding & 0.2517 & 0.3740 & 0.4373 & 0.7524 & 0.3193 & 0.4978 & 0.6022 & 0.8738 & 0.2500 & 0.3493 & 0.4072 & 0.7487 \\
& GoodTP & 0.2525 & 0.3710 & 0.4355 & 0.7560 & 0.3330 & 
0.5021 & 0.6046 & 0.8809 & 0.2562 & 0.3541 & 0.4121 & 
0.7577 \\
& DC & 0.2570 & 0.3779 & 0.4418 & 0.7699 & 0.3322 & 0.5020 & 0.6064 & 0.8827 & 0.2537 & 0.3522 & 0.4090 & 0.7491 \\
& DM & 0.2608 & \underline{0.3850} & 0.4419 & 0.7717 & 0.3372 & \underline{0.5105} & \underline{0.6153} & \underline{0.8918} & 0.2635 & 0.3592 & 0.4133 & \underline{0.7623} \\ 
& MTT & 0.2507 & 0.3783 & \underline{0.4453} & \underline{0.7749} & 0.3343 & 0.5063 & 0.6136 & 0.8837 & 0.2638 & 0.3676 & 0.4129 & 0.7421 \\
& HDD & \underline{0.2642} & 0.3773 & 0.4296 & 0.7668 & \underline{0.3512} & 0.5103 & 0.5874 & 0.8727 & \underline{0.2688} & \underline{0.3694} & \underline{0.4162} & 0.7524 \\
& TrajDC & \textbf{0.2840} & \textbf{0.3930} & \textbf{0.4515} & \textbf{0.7949} & \textbf{0.3542} & \textbf{0.5240} & \textbf{0.6205} & \textbf{0.9008} & \textbf{0.2728} & \textbf{0.3709} & \textbf{0.4230} & \textbf{0.7637}  \\
& Whole & \textit{0.3160} & \textit{0.4730} & \textit{0.5669} & \textit{0.8338} & \textit{0.3745} & \textit{0.5457} & \textit{0.6509} & \textit{0.9237} & \textit{0.3357} & \textit{0.4821} & \textit{0.5750} & \textit{0.8617}  \\
\hline

\multirow{10}{*}{T-Drive} & Random & 0.0853 & 0.1948 & 0.3157 & 0.5242 & 0.1922 & 0.3662 & 0.4886 & 0.7465 & 0.0727 & 0.1466 & 0.2385 & 0.4191 \\
& K-Center & 0.0935 & 0.2018 & 0.3210 & 0.5366 & 0.2027 & 0.3780 & 0.4960 & 0.7488 & 0.0830 & 0.1671 & 0.2592 & 0.4543  \\
& Herding & 0.0912 & 0.1955 & 0.3156 & 0.5193 & 0.2000 & 0.3620 & 0.4857 & 0.7395 & 0.0802 & 0.1550 & 0.2438 & 0.4202 \\
& GoodTP & 0.0918 & 0.2048 & 0.3222 & 0.5342 & 0.2087 & 0.3832 & 0.5035 & 0.7527 & 0.0942 & 0.1884 & 0.2779 & 0.4817 \\
& DC & 0.0893 & 0.2024 & 0.3250 & 0.5429 & 0.2030 & 0.3768 & 0.4973 & 0.7511 & 0.0965 & \underline{0.1884} & \underline{0.2779} & 0.4817 \\
& DM & 0.0890 & 0.2015 & 0.3204 & 0.5337 & 0.2165 & 0.3928 & 0.5169 & 0.7787 & 0.0962 & 0.1822 & 0.2768 & \underline{0.4953} \\ 
& MTT & 0.0898 & 0.2035 & 0.3203 & 0.5334 & 0.2155 & \underline{0.3962} & \underline{0.5186} & \underline{0.7832} & 0.0940 & 0.1830 & 0.2764 & 0.4896 \\
& HDD & \underline{0.1008} & \underline{0.2156} & \underline{0.3329} & \underline{0.5558} & \underline{0.2200} & 0.3865 & 0.4937 & 0.7524 & \underline{0.1015} & 0.1833 & 0.2753 & 0.4855 \\
& TrajDC & \textbf{0.1108} & \textbf{0.2224} & \textbf{0.3405} & \textbf{0.5726} & \textbf{0.2252} & \textbf{0.4050} & \textbf{0.5239} & \textbf{0.7870} & \textbf{0.1018} & \textbf{0.1897} & \textbf{0.2819} & \textbf{0.5069}  \\
& Whole & \textit{0.1068} & \textit{0.2174} & \textit{0.3374} & \textit{0.5669} & \textit{0.2353} & \textit{0.4274} & \textit{0.5532} & \textit{0.8346} & \textit{0.0988} & \textit{0.1825} & \textit{0.2799} & \textit{0.4927}  \\
 
\hline
\multirow{10}{*}{Geolife} & Random & 0.1978 & 0.3418 & 0.4492 & 0.6984 & 0.2517 & 0.4338 & 0.5824 & 0.7928 & 0.2018 & 0.3355 & 0.4356 & 0.7086 \\
& K-Center & 0.1970 & 0.3401 & 0.4542 & 0.7244 & 0.2522 & 0.4324 & 0.5810 & 0.7871 & 0.2092 & 0.3435 & 0.4446 & 0.7182  \\
& Herding & 0.2025 & 0.3394 & 0.4479 & 0.7138 & 0.2482 & 0.4272 & 0.5746 & 0.7794 & 0.1917 & 0.3175 & 0.4203 & 0.6808 \\
& GoodTP & 0.2112 & 0.3564 & 0.4689 & 0.7256 & 0.2567 & 0.4446 & 0.5879 & 0.7946 & 0.2092 & 0.3372 & 0.4408 & 0.7129 \\
& DC & 0.2137 & 0.3626 & 0.4681 & 0.7223 & 0.2573 & 0.4431 & 0.5900 & 0.7987 & 0.2080 & 0.3408 & 0.4399 & 0.7177 \\
& DM & 0.2198 & \underline{0.3691} & \underline{0.4707} & \underline{0.7308} & 0.2605 & \underline{0.4546} & \underline{0.6010} & \underline{0.8103} & 0.2108 & 0.3419 & 0.4448 & 0.7170 \\ 
& MTT & 0.2138 & 0.3575 & 0.4684 & 0.7255 & \underline{0.2635} & 0.4526 & 0.6002 & 0.8058 & \underline{0.2195} & 0.3463 & 0.4438 & \underline{0.7201} \\
& HDD & \textbf{0.2208} & 0.3602 & 0.4527 & 0.7343 & 0.2575 & 0.4447 & 0.5857 & 0.7985 & 0.2168 & \underline{0.3548} & \underline{0.4548} & 0.7142 \\
& TrajDC & \underline{0.2200} & \textbf{0.3718} & \textbf{0.4738} & \textbf{0.7421} & \textbf{0.2730} & \textbf{0.4642} & \textbf{0.6129} & \textbf{0.8194} & \textbf{0.2257} & \textbf{0.3576} & \textbf{0.4572} & \textbf{0.7344}  \\
& Whole & \textit{0.2302} & \textit{0.3672} & \textit{0.4710} & \textit{0.7434} & \textit{0.3141} & \textit{0.5138} & \textit{0.6555} & \textit{0.8679} & \textit{0.2373} & \textit{0.3779} & \textit{0.4801} & \textit{0.7622}  \\
\hline
\multicolumn{8}{l}{The best result in each column is bold, while the second is underlined.}
\end{tabular}
}
\end{center}
\vspace{-0.7cm}
\end{table*}

\textbf{Baselines.}
We compare TrajDC\footnote{Code repository: \url{https://github.com/Justin0107Justin/TrajDC}} with several representative baselines from two categories\footnote{Trajectory compression~\cite{wu2025pilot, yang2025intra} is not directly comparable to our setting because it typically controls compression by a compression ratio or a distortion constraint, whereas TrajDC predetermines the number of synthetic trajectories. }, including coreset construction methods 
(i.e., \emph{Random}, \emph{K-Center}, \emph{Herding}, and \emph{GoodTP})
and learning-based dataset condensation methods 
(i.e., \emph{DC}, \emph{DM}, \emph{MTT}, and \emph{HDD})
. In addition, we also report the performance of \emph{Whole}, which trains the downstream model on the full original training set without compression. Except for \emph{Whole}, all baselines first construct a reduced training set, which is then used to train the same downstream trajectory similarity model for a fair comparison. 

\begin{itemize}[leftmargin=*]
    \item \emph{Random}: Randomly samples a subset of trajectories from the original training set. 

    \item \emph{K-Center}~\cite{farahani2009facility}: Constructs a representative subset by minimizing the maximum distance between the trajectories and their nearest selected centers.
    
    \item \emph{Herding}~\cite{welling2009herding}: Selects trajectories by greedily matching feature statistics between the subset and the full dataset.

    \item \emph{GoodTP}~\cite{yuan2026goodtp}: A trajectory similarity learning oriented data selection framework that hierarchically organizes trajectories and uses Monte Carlo Tree Search to identify informative trajectories.
    
    \item \emph{DC}~\cite{zhao2021dataset}: A gradient matching based dataset condensation method that learns synthetic samples by aligning gradients computed on the condensed and original datasets.
    
    \item \emph{DM}~\cite{zhao2023dataset}: A distribution matching based dataset condensation method that learns synthetic samples by aligning the feature distributions of the condensed set and the original set under randomly sampled embedding networks.
    
    \item \emph{MTT}~\cite{cazenavette2022dataset}: A multi-step extension of gradient matching that matches student training tracks to expert tracks over multiple optimization steps.

    \item \emph{HDD}~\cite{li2026hyperbolic}: A hyperbolic extension of distribution matching that performs dataset distillation in hyperbolic space.
    
    \item \emph{Whole}: Trains the downstream model using the entire original training set without any compression, serving as an upper-bound reference for compression-based methods.
\end{itemize}
For a fair comparison, all the compared methods are constrained to select or synthesize 300 trajectories. 
Since trajectory similarity learning is built on pairwise trajectory relations, this corresponds to only $300 \times (300 - 1) / 2 = 44{,}850$ trajectory pairs, compared with $3000 \times (3000 - 1) / 2 = 4{,}498{,}500$ pairs in the original training set. 
Therefore, the compressed training set contains only 0.9970\% of the pairwise similarity samples of the full training set.

\textbf{Backbone Models.}
Unless otherwise specified, SIMFormer~\cite{yang2024simformer} is used both to generate condensed datasets and to evaluate their effectiveness in training trajectory similarity models. All compared methods are evaluated under the same backbone and evaluation protocol to ensure a fair comparison. In the cross-architecture evaluation (Section~\ref{exp: cross-architecture}), the condensed dataset produced by SIMFormer is reused to train other trajectory similarity models, including ConvTraj~\cite{chang2024revisiting} and CL-TSim~\cite{deng2022efficient}, without re-running the condensation process. All other experimental settings are kept unchanged.

\textbf{Evaluation Metrics.}
Following existing trajectory similarity learning studies~\cite{yao2022trajgat,yang2024simformer,chang2024revisiting,deng2022efficient}, we evaluate retrieval performance using hit ratio at top-$k$ (HR@$k$) and top-$k$ recall for top-$t$ ground-truth results (Recall-$t$@$k$). Both metrics are designed to evaluate whether the nearest trajectories retrieved by the learned similarity are consistent with those obtained using the ground-truth trajectory distance. Specifically, HR@$k$ measures the overlap between the top-$k$ trajectories retrieved by the learned model and those ranked by the ground-truth similarity. Recall-$t$@$k$ evaluates whether the top-$t$ most similar trajectories under the ground-truth distance can be successfully recalled within the top-$k$ retrieved results. Higher HR@$k$ and Recall-$t$@$k$ values indicate that the learned embeddings better preserve the ground-truth similarity relationships. 
In our experiments, we report HR@1, HR@10, HR@50, and R10@50, where different retrieval depths are used to assess the robustness of similarity approximation.

\textbf{Implementation Details.}
In the expert track training stage, we train 100 tracks as the source of the training set, with each track trained for 50 epochs. In the dataset distilling stage, we set the number of the synthetic trajectories $n$ to 300 (except for Sec.~\ref{sec: syn size}), and set the number of epochs $M$ for training the model on the real training set and the number of steps $N$ for training on the synthetic dataset to 3 and 10, respectively. To evaluate the performance of the synthetic dataset, we train a model on it for 100 epochs, select the best model using the validation set, and then test the best model on the test set. 
For the parameters related to the DLV module, the predefined maximum trajectory length $m$ and the trajectory length scaling factor $m_s$ are both set to 200, the scale parameter $b$ is set to 0.03, and the learning rate $\eta$ for $\mathbf{K}$ is set to 0.5. In the settings for the DFTA module, we uniformly mask 30\% of the trajectory points of raw trajectories to generate augmented trajectories, and set $\lambda_{nce}$ to 0.01. 
Note that, in order to verify whether trajectory augmentation benefits dataset condensation itself, we do not apply augmentation strategies during evaluating the performance of the synthetic dataset. 
For the parameters in the LCPM module, we adjust the regularization coefficient $\lambda$ according to the length distribution of the dataset itself, ensuring it satisfies the condition in Lem.~\ref{lem: length}. 

\textbf{Evaluation Platform.} We conduct the experiments using PyTorch (2.6.0+cu124 with Python 3.11.9) on a Linux (Ubuntu 22.04.5 LTS) machine
with GeForce RTX 3080 GPU 10G and Intel(R) Xeon(R) CPU
E5-2680 v4 2.40GHz 128G.

\subsection{Overall Performance.}
Table~\ref{tab: Comparison} summarizes the overall retrieval performance of TrajDC and all baselines on three real-world trajectory datasets under different similarity measures. Overall, a clear performance hierarchy can be observed: coreset construction methods are generally less competitive, learning-based dataset condensation methods achieve stronger results, and TrajDC delivers the best overall performance among all compared methods.
\begin{itemize}[leftmargin=*]
    \item Among the coreset baselines, GoodTP is consistently the strongest. It generally outperforms Random, K-Center, and Herding across datasets and similarity measures, suggesting that task-specific coreset construction is more effective than generic subset selection for trajectory similarity learning. One possible reason is that GoodTP is specifically designed for trajectory similarity modeling and uses supervised guidance together with hierarchical search to identify more informative trajectories.

    \item Among the learning-based condensation methods, DM, MTT, and HDD are generally more competitive, while DC is comparatively less consistent across datasets and metrics. Their relative strengths also vary across settings: HDD is often stronger on stricter metrics such as HR@1, whereas DM and MTT are often more competitive on broader retrieval metrics such as HR@10, HR@50, and R10@50. Overall, learning-based condensation methods usually outperform coreset construction methods, indicating that optimizing compressed training data is more effective than directly selecting a small subset of original trajectories.

    \item TrajDC achieves the best overall results among all compared methods. It obtains the best result in 35 out of 36 metrics across the three datasets, with the only exception being DTW HR@1 on Geolife, where HDD is slightly better. Compared with Whole, TrajDC still shows a gap in some settings, but it substantially narrows this gap and even surpasses Whole on all DTW and Fr\'echet metrics on T-drive, as well as on DTW HR@10 and HR@50 on Geolife. These results demonstrate that TrajDC is the most effective method among all the compared approaches for preserving trajectory similarity retrieval performance across different datasets and distance measures.
\end{itemize}

\begin{figure}[!b]
    \vspace{-0.2cm}
    \centering
    \includegraphics[width=\linewidth]{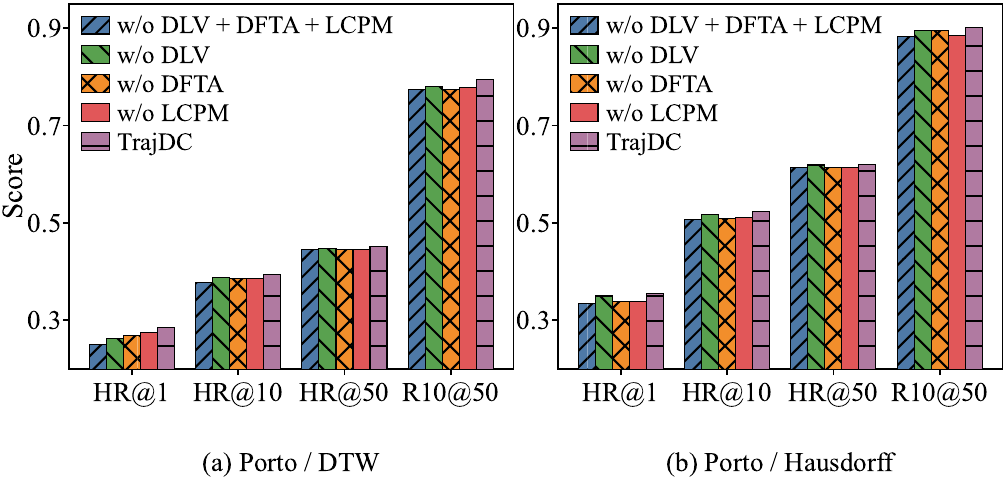}
    \vspace{-0.7cm}
    \caption{Performance of TrajDC and its variants on Porto}
    \label{fig:ablation_porto}
    \vspace{-0.3cm}
\end{figure}

\subsection{Ablation Analysis}

To gain insight into the effects of the different components of TrajDC, including the data-driven length variation (DLV), differentiation-free trajectory augmentation (DFTA), and length-constrained parameter matching (LCPM), we evaluate the following four variants:
\begin{itemize}
    \item \textbf{w/o DLV + DFTA + LCPM.} TrajDC without all its three modules, i.e., the MTT baseline.
    \item \textbf{w/o DLV.} TrajDC without the DLV module.
    \item \textbf{w/o DFTA.} TrajDC without the DFTA module.
    \item \textbf{w/o LCPM.} TrajDC without the LCPM module.
\end{itemize}
Figure~\ref{fig:ablation_porto} presents the ablation results on the Porto dataset under DTW and Hausdorff distances. Overall, TrajDC consistently achieves the best performance across all retrieval metrics, while each ablation leads to a noticeable performance drop, indicating that all components contribute to effective trajectory condensation.
Among the ablated variants, removing any single component results in degraded retrieval accuracy, particularly on stricter metrics such as HR@1, which are sensitive to fine-grained similarity preservation. When all components are removed, performance drops substantially, suggesting that directly applying generic dataset condensation pipelines is insufficient for trajectory similarity learning.
These results confirm that the proposed components play complementary roles in the condensation process, and that removing any of them disrupts the optimization dynamics required to synthesize effective condensed trajectories.

\begin{table}[!t]
\vspace{-0.4cm}
\caption{Time to update synthetic dataset once (s)}\label{tab:synthetic time}
\vspace{-0.4cm}
\begin{center}
\resizebox{0.98\linewidth}{!}{
\begin{tabular}{c|c|c|c|c}
\hline
\multirow{2}{*}{\textbf{Dataset}} & \multirow{2}{*}{\textbf{Distance}} & \multicolumn{2}{c|}{\textbf{Method}} & \multirow{2}{*}{\textbf{Time Increase}} \\
\cline{3-4}
 & & MTT & TrajDC &  \\

\hline
\multirow{3}{*}{Porto} & DTW & 2.0073 & 2.0586 & 2.56\% \\
 & Hausdorff & 1.9325 & 1.9653 & 1.70\% \\
 & Fr\'echet & 1.9366 & 2.0297 & 4.81\% \\
 \hline
\multirow{3}{*}{T-drive} & DTW & 1.9189 & 1.9339 & 0.78\% \\
 & Hausdorff & 1.9446 & 2.0054 & 3.12\% \\
 & Fr\'echet & 1.9932 & 2.0301 & 1.86\% \\
\hline
\end{tabular}
}
\end{center}
\vspace{-0.4cm}
\end{table}

\begin{table}[H]
\vspace{-0.4cm}
\caption{Training time per epoch (s)}\label{tab:training time}
\vspace{-0.4cm}
\begin{center}
\resizebox{0.98\linewidth}{!}{
\begin{tabular}{c|c|c|c|c}
\hline
\textbf{Dataset} & \textbf{Distance} & \textbf{Original} & \textbf{Condensed} & \textbf{Time Reduction} \\

\hline
\multirow{3}{*}{Porto} & DTW & 1.2360 & 0.0494 & 96.01\% \\
 & Hausdorff & 1.1860 & 0.0507 & 95.73\% \\
 & Fr\'echet & 1.1539 & 0.0551 & 95.22\% \\
 \hline
\multirow{3}{*}{T-drive} & DTW & 1.4045 & 0.0643 & 95.43\% \\
 & Hausdorff & 1.5115 & 0.0727 & 95.19\% \\
 & Fr\'echet & 1.3890 & 0.0699 & 94.97\% \\
\hline
\end{tabular}
}
\end{center}
\vspace{-0.5cm}
\end{table}

\subsection{Efficiency}
We evaluate the efficiency of TrajDC from two aspects, as reported in Table~\ref{tab:synthetic time} and Table~\ref{tab:training time}.
Table~\ref{tab:synthetic time} compares the efficiency of the dataset condensation process between TrajDC and MTT. Since TrajDC is built upon MTT, this comparison focuses on the additional overhead introduced by our extensions. 
The reported condensation time focuses on the optimization process of generating condensed data, without accounting for all auxiliary costs.
Under this setting, TrajDC incurs a modest increase in condensation time compared with MTT, while remaining in the same efficiency range.
Moreover, Table~\ref{tab:training time} reports the 
training time (of an epoch) of trajectory similarity models when trained on the original dataset and on the condensed dataset produced by TrajDC. Training on condensed data consistently achieves significant speedups over training on the full dataset, as the model is trained on a much smaller set of trajectories with the same architecture and optimization settings.
Overall, TrajDC introduces only limited overhead during dataset condensation while substantially reducing downstream training cost, resulting in an efficient and practical training pipeline for trajectory similarity learning.

\begin{table}[!t]
\vspace{-0.2cm}
\begin{center}
\caption{Cross-architecture performance comparison of different condensation methods on Porto}
\vspace{-0.1cm}
\label{tab:cross-architecture}
\begin{tabular}{c|c|c|c|c|c}
\hline
\multirow{2}{*}{\textbf{Models}} & \multirow{2}{*}{\textbf{Methods}} & \multicolumn{4}{c}{\textbf{Top-k Similarity Search@DTW}} \\
\cline{3-6}
& & \textbf{HR@1} & \textbf{HR@10} & \textbf{HR@50} & \textbf{R10@50} \\
\hline
\multirow{6}{*}{ConvTraj} 
& Random & 0.2492 & 0.3959 & 0.4939 & 0.7538 \\
& K-Center & 0.2307 & 0.3839 & 0.4811 & 0.7429 \\ 
& Herding & 0.2230 & 0.3746 & 0.4805 & 0.7331 \\
& GoodTP & 0.2082 & 0.3642 & 0.4801 & 0.7244 \\
& DC & 0.2417 & 0.3990 & 0.4991 & 0.7595 \\
& DM & 0.2118 & 0.3722 & 0.4851 & 0.7266 \\ 
& MTT & 0.2372 & 0.3906 & 0.4870 & 0.7366 \\
& HDD & 0.2237 & 0.3729 & 0.4496 & 0.6942 \\  
& \textbf{TrajDC} & \textbf{0.2805} & \textbf{0.4305} & \textbf{0.5036} & \textbf{0.7888} \\
\hline
\multirow{6}{*}{CL-Tsim} 
& Random & 0.1968 & 0.2913 & 0.3391 & 0.5818 \\
& K-Center & 0.1913 & 0.2916 & 0.3419 & 0.5825 \\
& Herding & 0.1978 & 0.2955 & 0.3505 & 0.5900 \\
& GoodTP & 0.1772 & 0.2652 & 0.3168 & 0.5487 \\
& DC & 0.2010 & 0.2982 & 0.3504 & 0.5961 \\
& DM & 0.1718 & 0.2537 & 0.3043 & 0.5378 \\
& MTT & 0.1958 & 0.2959 & 0.3408 & 0.5828 \\
& HDD & 0.1945 & 0.2857 & 0.3350 & 0.5765 \\ 
& \textbf{TrajDC} & \textbf{0.2055} & \textbf{0.3211} & \textbf{0.3719} & \textbf{0.6275} \\
\hline
\end{tabular}
\end{center}
\vspace{-0.3cm}
\end{table}

\subsection{Cross-Architecture Performance}\label{exp: cross-architecture}
Table~\ref{tab:cross-architecture} reports the cross-architecture evaluation results on the Porto dataset under the DTW distance. In this experiment, the condensed dataset is generated once using SIMFormer (Transformer-based model) as the backbone model and is then reused to train different model architectures, including ConvTraj (CNN-based model) and CL-TSim (RNN-based model), without re-running the condensation process. 
Among the coreset baselines, GoodTP performs slightly worse than Random, K-Center, and Herding in this cross-architecture setting, suggesting that its selected subset is less transferable across model architectures. Among the learning-based condensation baselines, DC and MTT show relatively stronger transfer performance, whereas DM and HDD are generally less competitive. Among all the baselines, TrajDC consistently outperforms all baseline condensation methods across different backbone models. Overall, these results show that TrajDC produces condensed trajectories with better architectural robustness and transferability than all the compared coreset-based and 
condensation-based methods.

\begin{figure}[H]
    \centering
    \vspace{-0.2cm}
    \includegraphics[width=\linewidth]{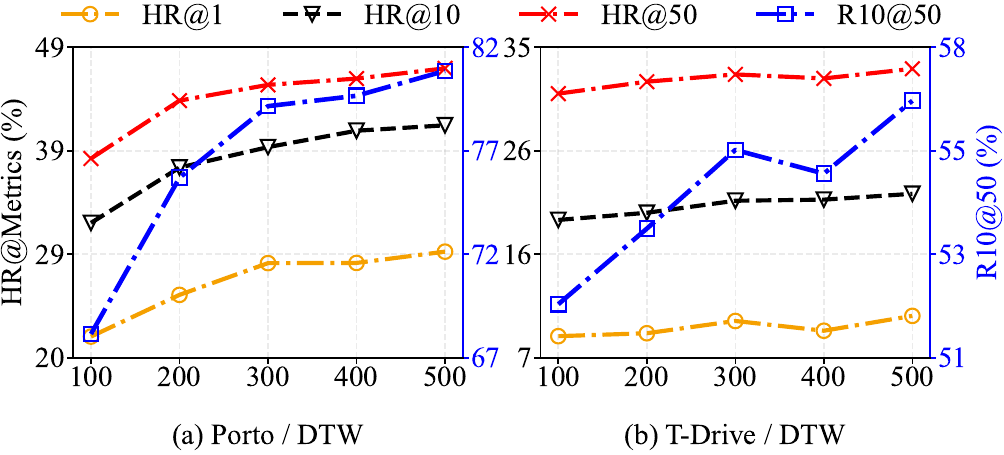}
    \vspace{-0.7cm}
    \caption{Effect of the condensation size $n$}
    \label{fig:syndatasetsize}
    \vspace{-0.3cm}
\end{figure}

\subsection{Effect of the Size of Condensed Datasest}\label{sec: syn size}

We examine the effect of the condensation size on model performance. 
Here, the condensation size $n$ means the number of synthetic trajectories. 
Note that for a trajectory similarity learning dataset containing $n$ trajectories, its size is defined as the number of trajectory pairs that can be formed, i.e., $n(n-1)/2$. 
Figure~\ref{fig:syndatasetsize} shows the results under different condensation ratios on the Porto and T-Drive datasets with the DTW distance.
As the condensed dataset size increases, performance consistently improves across all metrics. The gains are most pronounced when increasing from very small budgets, while further enlarging the condensed set yields diminishing returns. Notably, TrajDC achieves competitive performance even with relatively small condensed datasets, demonstrating its ability to preserve essential trajectory similarity information under limited budgets.
These results indicate that TrajDC allows flexible trade-offs between performance and efficiency by adjusting the condensation size.

\begin{figure}[!t]
    \centering
    \vspace{-0.3cm}
    \includegraphics[width=\linewidth]{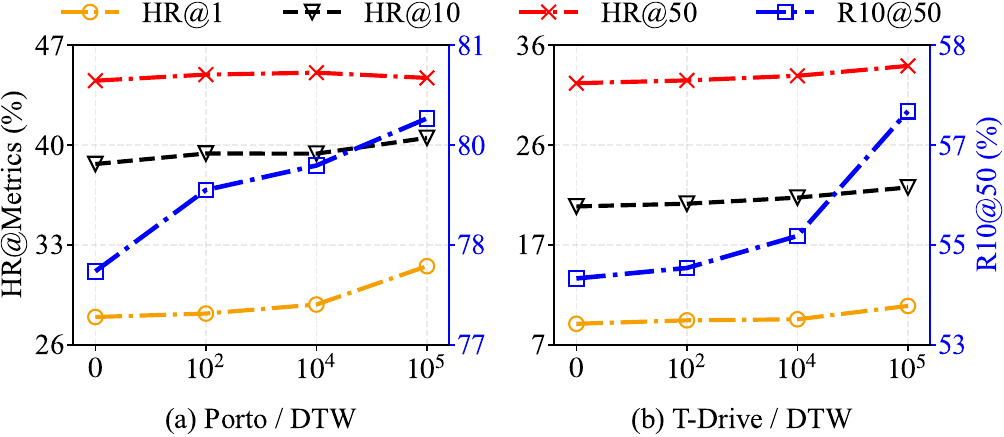}
    \vspace{-0.7cm}
    \caption{Effect of the regularization coefficient $\lambda$}
    \label{fig:LenNorm}
    \vspace{-0.2cm}
\end{figure}

\begin{table}[H]
\vspace{-0.4cm}
\caption{Performance comparison of different STE methods on two datasets with DTW}
\vspace{-0.4cm}
\label{tab:ste_performance}
\begin{center}
\resizebox{0.98\linewidth}{!}{
\begin{tabular}{c|c|c|c|c|c}
\hline
\multirow{2}{*}{\textbf{Datasets}} & \multirow{2}{*}{\textbf{STE Methods}} & \multicolumn{4}{c}{\textbf{Top-k Similarity Search@DTW}} \\
\cline{3-6}
& & \textbf{HR@1} & \textbf{HR@10} & \textbf{HR@50} & \textbf{R10@50} \\
\hline
\multirow{3}{*}{Porto} 
& local & 0.2738 & 0.3882 & 0.4456 & 0.7908 \\
& global & 0.2733 & 0.3883 & 0.4495 & 0.7880 \\
& local + global & \textbf{0.2840} & \textbf{0.3930} & \textbf{0.4515} & \textbf{0.7949} \\
\hline
\multirow{3}{*}{T-Drive} 
& local & 0.0987 & 0.2123 & 0.3267 & 0.5514 \\
& global & 0.1042 & 0.2141 & 0.3271 & 0.5556 \\
& local + global & \textbf{0.1108} & \textbf{0.2242} & \textbf{0.3405} & \textbf{0.5726} \\
\hline
\end{tabular}
}
\end{center}
\vspace{-0.5cm}
\end{table}

\begin{figure}[H]
    \centering
    \vspace{-0.4cm}
    \includegraphics[width=0.95\linewidth]{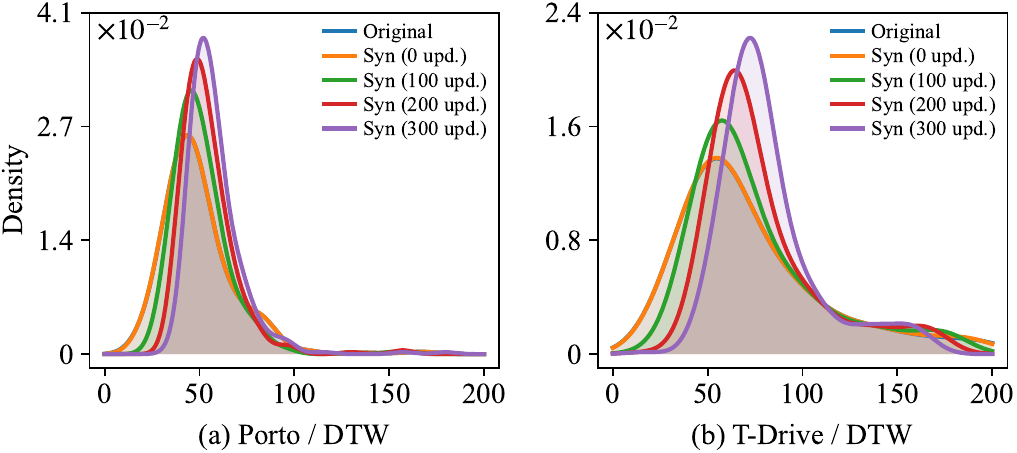}
    \vspace{-0.4cm}
    \caption{Visualization of the length distribution under different training epochs}
    \label{fig:LenPDF}
    \vspace{-0.4cm}
\end{figure}

\subsection{Length-Variation-Related Experiments}
We further analyze several key design choices of TrajDC.
Figure~\ref{fig:LenNorm} studies the impact of the length-variable condensation loss $L_{\mathrm{LC}}$ by varying its weighting coefficient $\lambda$. 
The results indicates that explicitly introducing length awareness into dataset condensation provides an effective control signal for shaping synthetic trajectories, allowing TrajDC to better adapt trajectory representations to the similarity learning objective.
Figure~\ref{fig:LenPDF} illustrates the evolution of trajectory length distributions of the condensed dataset over training epochs. The synthetic trajectories dynamically adjust their lengths during optimization and eventually stabilize, confirming that TrajDC learns task-driven length configurations rather than enforcing a fixed or predefined length distribution.
Table~\ref{tab:ste_performance} evaluates the proposed gradient estimation method in Eq.~\ref{eq:ste_local_global}. Replacing it with alternative estimators consistently degrades performance, demonstrating that accurate gradient estimation is important for effective optimization under non-differentiable trajectory operations.
Overall, these results provide further evidence that TrajDC effectively combines length-variable condensation with tailored optimization techniques.

\begin{table}[!t]
\vspace{-0.4cm}
\begin{center}
\caption{Performance Comparison of Different Data Augmentation Strategies on DTW and Hausdorff Distance Metrics}
\label{tab:augmentation_strategies}
\vspace{-0.3cm}
\resizebox{0.98\linewidth}{!}{
\begin{tabular}{c|C{0.45cm}|C{0.45cm}|c|c|c|c}
\hline
\multirow{2}{*}{\textbf{Distance}} & \multicolumn{2}{c|}{\textbf{Aug Timing}} & \multicolumn{4}{c}{\textbf{Top-k Similarity Search}} \\
\cline{2-7}
& \textbf{T} & \textbf{D} & \textbf{HR@1} & \textbf{HR@10} & \textbf{HR@50} & \textbf{R10@50} \\
\hline
\multirow{4}{*}{DTW} 
& 0 & 0 & 0.2507 & 0.3783 & 0.4453 & 0.7749 \\
& 1 & 0 & 0.2607 & 0.3848 & 0.4447 & 0.7825 \\
& 0 & 1 & 0.2450 & 0.3648 & 0.4341 & 0.7497 \\
& 1 & 1 & \textbf{0.2728} & \textbf{0.3897} & \textbf{0.4480} & \textbf{0.7847} \\
\hline
\multirow{4}{*}{Hausdorff} 
& 0 & 0 & 0.3343 & 0.5063 & 0.6136 & 0.8837 \\
& 1 & 0 & 0.3345 & 0.5147 & 0.6162 & 0.8892 \\
& 0 & 1 & 0.3222 & 0.4997 & 0.6023 & 0.8781 \\
& 1 & 1 & \textbf{0.3390} & \textbf{0.5160} & \textbf{0.6193} & \textbf{0.8910} \\
\hline
\end{tabular}
}
\end{center}
\vspace{-0.3cm}
\end{table}

\subsection{Effect of Augmentation Timing on Dataset Condensation}
Table~\ref{tab:augmentation_strategies} reports the effect of introducing data augmentation at different stages of the condensation process. Here, T and D denote applying augmentation during model training step and dataset distillation step, respectively. 
When augmentation is applied only during training, the performance is improved over the setting without augmentation, suggesting that augmentation helps the model learn more robust similarity patterns from the condensed data. In contrast, applying augmentation only during distillation leads to worse results than the no-augmentation baseline on both distance measures. This indicates that introducing augmented views into synthetic data optimization alone is insufficient, and may even weaken the quality of the condensed trajectories when the downstream training stage does not benefit from the same augmentation strategy. Overall, these results suggest that the effectiveness of trajectory augmentation depends not only on whether it is used, but also on when it is introduced, with the best strategy being to apply it throughout both training and condensation.

%% file: part5_related.tex
\section{Related Work}\label{sec: related}
\subsection{Free-Space Trajectory Similarity Learning}
The free-space trajectory similarity learning methods directly measure the similarity of raw trajectories consisting of GPS points~\cite{deng2024learning, chang2024revisiting, yang2024simformer, deng2027lbtrajrep}. We divide these methods according to backbone models they used. Among the RNN-based methods, t2vec~\cite{li2018deep} is the pioneer work of representing trajectories as vectors. Subsequently,
~\cite{chang2023contrastive,zhou2024red} enhance t2vec from different perspectives. 
Afterward, CL-TSim~\cite{deng2022efficient} introduces contrastive method by creating positive and negative samples. 
Among the CNN-based methods, 
ConvTraj~\cite{chang2024revisiting} transforms trajectories into raster image and uses CNN to capture multi-scale similarity. Among the Attention-based methods, TrajCL~\cite{chang2023contrastive} introduces four trajectory augmentation methods, and captures similarity from spatial and structural perspectives. Recently, Traj2Hash~\cite{deng2024learning} proposes to encode trajectories into Hamming space and makes full use of the properties of non-learned measures. SIMformer~\cite{yang2024simformer} proposes that using other vector distances instead of Euclidean distance would be beneficial for the approximation performance. However, despite their strong empirical performance, they usually require expensive training on abundant trajectory samples, and the cost becomes even higher when retraining is needed under different settings.

\subsection{Dataset Condensation}
Dataset condensation (i.e., dataset distillation) aims to generate a small, condensed dataset such that the models trained on this dataset have similar test performance to those trained on the full, original dataset~\cite{xu2026c, kwon2026effective, li2026hyperbolic}.
Most existing studies have focused on the image domain. Wang et al.~\cite{tongzhouw2018datasetdistillation} firstly propose dataset condensation, and they represent the model parameters as a function of condensation images and use gradient-based hyperparameter to update them. Subsequently, a series studies significantly improve the performance by matching gradients~\cite{zhao2021dataset}, matching distribution~\cite{cazenavette2022dataset, zhao2023improved, li2026hyperbolic}, matching multi-step parameters~\cite{zhao2023dataset, du2023minimizing}, and adopting augmentations~\cite{zhao2021datasetaug, cui2023scaling, zhang2023accelerating}, etc. Recently, Miao et al.~\cite{miao2024less} and Liu et al.~\cite{liu2024dataset} introduce dataset condensation into time series forecasting and classification, respectively. 
The former attempts to extract temporal correlations of time series data, including seasonality and trend, during the dataset distilling stage. The latter decomposes the time series data into the time and the frequency domain, and matches gradients on both of them.
However, trajectories differ fundamentally from images and time series in terms of spatial structure and length variability, making existing condensation techniques suboptimal when applied to trajectory data.

%% file: part6_conclusion.tex
\section{Conclusion}\label{sec: conlusion}

In this paper, we study the problem of trajectory dataset condensation for similarity learning and propose TrajDC, a trajectory-specific condensation framework that synthesizes a compact set of trajectories for efficient similarity model training. 
TrajDC treats trajectory length as an optimizable property and leverages trajectory augmentations as auxiliary training signals during condensation, without requiring the augmentation operations to be differentiable, which allows length and content variations to be jointly exploited for similarity learning.
Extensive experiments on real-world datasets demonstrate that TrajDC consistently outperforms existing condensation baselines,
while substantially reducing the downstream training cost of trajectory similarity learning.
As future work, we plan to extend trajectory dataset condensation to low-quality trajectory datasets, aiming to simultaneously reduce dataset size, preserve training effectiveness, and improve overall data quality.

%% file: main.bbl
\begin{thebibliography}{10}
\providecommand{\url}[1]{#1}
\csname url@samestyle\endcsname
\providecommand{\newblock}{\relax}
\providecommand{\bibinfo}[2]{#2}
\providecommand{\BIBentrySTDinterwordspacing}{\spaceskip=0pt\relax}
\providecommand{\BIBentryALTinterwordstretchfactor}{4}
\providecommand{\BIBentryALTinterwordspacing}{\spaceskip=\fontdimen2\font plus
\BIBentryALTinterwordstretchfactor\fontdimen3\font minus \fontdimen4\font\relax}
\providecommand{\BIBforeignlanguage}[2]{{%
\expandafter\ifx\csname l@#1\endcsname\relax
\typeout{** WARNING: IEEEtran.bst: No hyphenation pattern has been}%
\typeout{** loaded for the language `#1'. Using the pattern for}%
\typeout{** the default language instead.}%
\else
\language=\csname l@#1\endcsname
\fi
#2}}
\providecommand{\BIBdecl}{\relax}
\BIBdecl

\bibitem{lin2023origin}
Y.~Lin, H.~Wan, J.~Hu, S.~Guo, B.~Yang, Y.~Lin, and C.~S. Jensen, ``Origin-destination travel time oracle for map-based services,'' \emph{SIGMOD}, vol.~1, no.~3, pp. 1--27, 2023.

\bibitem{wang2024multi}
C.~Wang, L.~Chen, S.~Shang, C.~S. Jensen, and P.~Kalnis, ``Multi-scale detection of anomalous spatio-temporal trajectories in evolving trajectory datasets,'' in \emph{KDD}, 2024, pp. 2980--2990.

\bibitem{zhou2024red}
S.~Zhou, S.~Shang, L.~Chen, C.~S. Jensen, and P.~Kalnis, ``Red: Effective trajectory representation learning with comprehensive information,'' \emph{PVLDB}, vol.~18, no.~2, pp. 80--92, 2024.

\bibitem{deng2022efficient}
L.~Deng, Y.~Zhao, Z.~Fu, H.~Sun, S.~Liu, and K.~Zheng, ``Efficient trajectory similarity computation with contrastive learning,'' in \emph{CIKM}, 2022, pp. 365--374.

\bibitem{deng2024learning}
L.~Deng, Y.~Zhao, J.~Chen, S.~Liu, Y.~Xia, and K.~Zheng, ``Learning to hash for trajectory similarity computation and search,'' in \emph{ICDE}, 2024, pp. 4491--4503.

\bibitem{hu2023spatio}
D.~Hu, L.~Chen, H.~Fang, Z.~Fang, T.~Li, and Y.~Gao, ``Spatio-temporal trajectory similarity measures: A comprehensive survey and quantitative study,'' \emph{TKDE}, vol.~36, no.~5, pp. 2191--2212, 2023.

\bibitem{yao2019computing}
D.~Yao, G.~Cong, C.~Zhang, and J.~Bi, ``Computing trajectory similarity in linear time: A generic seed-guided neural metric learning approach,'' in \emph{ICDE}, 2019, pp. 1358--1369.

\bibitem{yao2022trajgat}
D.~Yao, H.~Hu, L.~Du, G.~Cong, S.~Han, and J.~Bi, ``Trajgat: A graph-based long-term dependency modeling approach for trajectory similarity computation,'' in \emph{KDD}, 2022, pp. 2275--2285.

\bibitem{miao2025federated}
H.~Miao, Z.~Liu, Y.~Zhao, K.~Zheng, Y.~Zhang, and C.~S. Jensen, ``Federated trajectory similarity learning with privacy-preserving clustering,'' in \emph{ICDE}, 2025, pp. 959--972.

\bibitem{han2021graph}
P.~Han, J.~Wang, D.~Yao, S.~Shang, and X.~Zhang, ``A graph-based approach for trajectory similarity computation in spatial networks,'' in \emph{KDD}, 2021, pp. 556--564.

\bibitem{fang2022spatio}
Z.~Fang, Y.~Du, X.~Zhu, D.~Hu, L.~Chen, Y.~Gao, and C.~S. Jensen, ``Spatio-temporal trajectory similarity learning in road networks,'' in \emph{KDD}, 2022, pp. 347--356.

\bibitem{chang2024revisiting}
Z.~Chang, L.~Yu, H.~Li, S.~Wu, G.~Chen, and D.~Zhang, ``Revisiting cnns for trajectory similarity learning,'' \emph{PVLDB}, vol.~18, no.~4, pp. 1013--1021, 2024.

\bibitem{yang2022tmn}
P.~Yang, H.~Wang, D.~Lian, Y.~Zhang, L.~Qin, and W.~Zhang, ``Tmn: trajectory matching networks for predicting similarity,'' in \emph{ICDE}, 2022, pp. 1700--1713.

\bibitem{chang2025general}
Z.~Chang, D.~Wang, X.~Tang, K.~Chow, and J.~Yin, ``General neural embedding for sequence distance approximation,'' in \emph{KDD}, 2025, pp. 1066--1075.

\bibitem{chang2024trajectory}
Y.~Chang, E.~Tanin, G.~Cong, C.~S. Jensen, and J.~Qi, ``Trajectory similarity measurement: An efficiency perspective,'' \emph{PVLDB}, vol.~17, no.~9, pp. 2293--2306, 2024.

\bibitem{hu2025simrn}
D.~Hu, Y.~Li, L.~Chen, Z.~Fang, Y.~Li, Y.~Gao, and T.~Li, ``Simrn: Trajectory similarity learning in road networks based on distributed deep reinforcement learning,'' \emph{PVLDB}, vol.~18, no.~7, pp. 2057--2069, 2025.

\bibitem{si2025having}
J.~Si, H.~Yuan, X.~Li, N.~Jiang, X.~Ma, G.~Li, and S.~Wang, ``Having it both ways: Single trajectory embedding for similarity computation with pairwise learning,'' in \emph{ICDE}, 2025, pp. 474--486.

\bibitem{welling2009herding}
M.~Welling, ``Herding dynamical weights to learn,'' in \emph{ICML}, 2009, pp. 1121--1128.

\bibitem{farahani2009facility}
R.~Z. Farahani and M.~Hekmatfar, \emph{Facility location: concepts, models, algorithms and case studies}.\hskip 1em plus 0.5em minus 0.4em\relax Springer Science \& Business Media, 2009.

\bibitem{agarwal2004approximating}
P.~K. Agarwal, S.~Har-Peled, and K.~R. Varadarajan, ``Approximating extent measures of points,'' \emph{JACM}, vol.~51, no.~4, pp. 606--635, 2004.

\bibitem{chai2023goodcore}
C.~Chai, J.~Liu, N.~Tang, J.~Fan, D.~Miao, J.~Wang, Y.~Luo, and G.~Li, ``Goodcore: Data-effective and data-efficient machine learning through coreset selection over incomplete data,'' \emph{SIGMOD}, vol.~1, no.~2, pp. 1--27, 2023.

\bibitem{yuan2026goodtp}
H.~Yuan and G.~Cong, ``Goodtp: An effective data selection framework for enhancing trajectory similarity learning via monte carlo tree search,'' \emph{SIGMOD}, vol.~4, no.~3, pp. 1--27, 2026.

\bibitem{zhao2021dataset}
B.~Zhao, K.~R. Mopuri, and H.~Bilen, ``Dataset condensation with gradient matching,'' in \emph{ICLR}, 2021.

\bibitem{zhao2023improved}
G.~Zhao, G.~Li, Y.~Qin, and Y.~Yu, ``Improved distribution matching for dataset condensation,'' in \emph{CVPR}, 2023, pp. 7856--7865.

\bibitem{cazenavette2022dataset}
G.~Cazenavette, T.~Wang, A.~Torralba, A.~A. Efros, and J.-Y. Zhu, ``Dataset distillation by matching training trajectories,'' in \emph{CVPR}, 2022, pp. 4750--4759.

\bibitem{du2023minimizing}
J.~Du, Y.~Jiang, V.~Y. Tan, J.~T. Zhou, and H.~Li, ``Minimizing the accumulated trajectory error to improve dataset distillation,'' in \emph{CVPR}, 2023, pp. 3749--3758.

\bibitem{zhang2023accelerating}
L.~Zhang, J.~Zhang, B.~Lei, S.~Mukherjee, X.~Pan, B.~Zhao, C.~Ding, Y.~Li, and D.~Xu, ``Accelerating dataset distillation via model augmentation,'' in \emph{CVPR}, 2023, pp. 11\,950--11\,959.

\bibitem{miao2024less}
H.~Miao, Z.~Liu, Y.~Zhao, C.~Guo, B.~Yang, K.~Zheng, and C.~S. Jensen, ``Less is more: Efficient time series dataset condensation via two-fold modal matching,'' \emph{PVLDB}, vol.~18, no.~2, pp. 226--238, 2024.

\bibitem{liu2024dataset}
Z.~Liu, K.~Hao, G.~Zheng, and Y.~Yu, ``Dataset condensation for time series classification via dual domain matching,'' in \emph{KDD}, 2024, pp. 1980--1991.

\bibitem{yi1998efficient}
B.-K. Yi, H.~V. Jagadish, and C.~Faloutsos, ``Efficient retrieval of similar time sequences under time warping,'' in \emph{ICDE}, 1998, pp. 201--208.

\bibitem{VlachosGK02}
M.~Vlachos, D.~Gunopulos, and G.~Kollios, ``Discovering similar multidimensional trajectories,'' in \emph{ICDE}, 2002, pp. 673--684.

\bibitem{chen2005robust}
L.~Chen, M.~T. {\"O}zsu, and V.~Oria, ``Robust and fast similarity search for moving object trajectories,'' in \emph{SIGMOD}, 2005, pp. 491--502.

\bibitem{alt1995computing}
H.~Alt and M.~Godau, ``Computing the fr{\'e}chet distance between two polygonal curves,'' \emph{IJCGA}, vol.~5, no. 01n02, pp. 75--91, 1995.

\bibitem{zhao2021datasetaug}
B.~Zhao and H.~Bilen, ``Dataset condensation with differentiable siamese augmentation,'' in \emph{ICML}, 2021, pp. 12\,674--12\,685.

\bibitem{chang2023contrastive}
Y.~Chang, J.~Qi, Y.~Liang, and E.~Tanin, ``Contrastive trajectory similarity learning with dual-feature attention,'' in \emph{ICDE}, 2023, pp. 2933--2945.

\bibitem{yang2024simformer}
C.~Yang, R.~Jiang, X.~Xu, C.~Xiao, and K.~Sezaki, ``Simformer: Single-layer vanilla transformer can learn free-space trajectory similarity,'' \emph{PVLDB}, vol.~18, no.~2, pp. 390--398, 2024.

\bibitem{cui2023scaling}
J.~Cui, R.~Wang, S.~Si, and C.-J. Hsieh, ``Scaling up dataset distillation to imagenet-1k with constant memory,'' in \emph{ICML}, 2023, pp. 6565--6590.

\bibitem{oord2018representation}
A.~v.~d. Oord, Y.~Li, and O.~Vinyals, ``Representation learning with contrastive predictive coding,'' \emph{arXiv preprint arXiv:1807.03748}, 2018.

\bibitem{zhao2023dataset}
B.~Zhao and H.~Bilen, ``Dataset condensation with distribution matching,'' in \emph{WACV}, 2023, pp. 6514--6523.

\bibitem{bengio2013estimating}
Y.~Bengio, N.~L{\'e}onard, and A.~Courville, ``Estimating or propagating gradients through stochastic neurons for conditional computation,'' \emph{arXiv preprint arXiv:1308.3432}, 2013.

\bibitem{chang2024efficiency}
Y.~Chang, E.~Tanin, G.~Cong, C.~S. Jensen, and J.~Qi, ``Trajectory similarity measurement: An efficiency perspective,'' \emph{PVLDB}, vol.~17, no.~9, pp. 2293--2306, 2024.

\bibitem{yuan2012discovering}
J.~Yuan, Y.~Zheng, and X.~Xie, ``Discovering regions of different functions in a city using human mobility and pois,'' in \emph{KDD}, 2012, pp. 186--194.

\bibitem{zheng2010geolife}
Y.~Zheng, X.~Xie, W.-Y. Ma \emph{et~al.}, ``Geolife: A collaborative social networking service among user, location and trajectory.'' \emph{IEEE Data Eng. Bull.}, vol.~33, no.~2, pp. 32--39, 2010.

\bibitem{wu2025pilot}
K.~Wu, B.~Zheng, and W.~Sun, ``Pilot-c: Physics-informed low-distortion optimal trajectory compression,'' \emph{PVLDB}, vol.~19, no.~4, p. 536–548, 2025.

\bibitem{yang2025intra}
L.~Yang, X.~Cheng, Y.~Liao, R.~Li, and G.~Xie, ``Intra-trajectory error balancing and inter-trajectory feature point clustering for trajectory compression,'' \emph{TKDE}, vol.~37, no.~9, pp. 5330--5345, 2025.

\bibitem{li2026hyperbolic}
W.~Li, G.~Li, K.~Maeda, T.~Ogawa, and M.~Haseyama, ``Hyperbolic dataset distillation,'' in \emph{NeurIPS}, 2026, pp. 67\,427--67\,458.

\bibitem{deng2027lbtrajrep}
L.~Deng, H.~Meng, Y.~Zhang, Y.~Zhao, T.~B. Pedersen, K.~Zheng, and C.~S. Jensen, ``Using lower-bound representations for trajectory similarity learning,'' \emph{PVLDB}, 2026.

\bibitem{li2018deep}
X.~Li, K.~Zhao, G.~Cong, C.~S. Jensen, and W.~Wei, ``Deep representation learning for trajectory similarity computation,'' in \emph{ICDE}, 2018, pp. 617--628.

\bibitem{xu2026c}
S.~Xu, F.~Li, X.~Wang, Z.~Yang, and X.~Lin, ``C2tc: A training-free framework for efficient tabular data condensation,'' in \emph{ICDE}, 2026.

\bibitem{kwon2026effective}
T.~Kwon, Y.~Choi, Y.~Kim, and K.~Shin, ``Effective dataset distillation for spatio-temporal forecasting with bi-dimensional compression,'' in \emph{ICDE}, 2026.

\bibitem{tongzhouw2018datasetdistillation}
T.~Wang, J.-Y. Zhu, A.~Torralba, and A.~A. Efros, ``Dataset distillation,'' \emph{arXiv preprint arXiv:1811.10959}, 2018.

\end{thebibliography}
